\pdfoutput=1
\documentclass[journal ]{IEEEtran}
\usepackage{amsmath,amsfonts, amsthm}
\usepackage{array}
\usepackage[caption=false,font=normalsize,labelfont=sf,textfont=sf]{subfig}
\usepackage{textcomp}
\usepackage{stfloats}
\usepackage{url}
\usepackage{verbatim}
\usepackage{graphicx}
\usepackage{algorithm}
\usepackage{algorithmicx}
\usepackage{algpseudocode} 
\usepackage{cite}

\newtheorem{prop}{Property}
\newtheorem{remark}{Remark}
\newtheorem{corollary}{Corollary}

\begin{document}

\title{Robust Optimization of Average RIS-Aided Downlink Performance without Per-Slot Instantaneous CSI}

\author{Thomas {Ketseoglou},~\IEEEmembership{Senior Member,~IEEE,} and Ender {Ayanoglu},~\IEEEmembership{Fellow,~IEEE}
\thanks{T. Ketseoglou is with the Electrical Engineering and Computer Science Department, University of California, Irvine, USA (e-mail:t.ketseoglou@uci.edu)}%
\thanks{E. Ayanoglu is with the Electrical Engineering and Computer Science Department, University of California, Irvine, USA (e-mail:ayanoglu@uci.edu). This work was partially supported by NSF grant 2030029.}}

\maketitle

\begin{abstract}
In this paper, we investigate the maximization of the RIS-Aided average received Signal-to-Noise Ratio ($\mathrm {SNR}$) at the User Equipment (UE), without using per-slot Instantaneous Channel State Information (ICSI) during data transmission. Such per-slot ICSI is required in current techniques that use Maximum Ratio Transmission (MRT), thus increasing complexity, reducing throughput, and deteriorating performance due to estimation errors. Based on theoretical results, we show that it is possible to maximize the average $\mathrm {SNR}$, without using per-slot ICSI during data transmission, and achieve essentially the same performance as MRT in the large-RIS-size regime, with an explicitly quantified finite-size performance gap. Then, we propose a novel and very efficient regularized Riemannian Stochastic Gradient Descent (RSGD) method that performs very close to  our theoretically predicted results, achieves better performance than MRT without using per-slot ICSI, and offers a much higher Quality of Service (QoS). As our results show, the proposed method needs only a few estimated channel samples during training at the beginning of each time frame and converges very quickly to nearly optimal performance during testing with new channel samples. 

\end{abstract}

\section{{I}NTRODUCTION}
Reconfigurable Intelligent Surfaces (RISs) constitute one of the main thrusts toward 6G wireless communications. We first discuss the works most directly related to our results, which span channel estimation, improved performance in the Stochastic CSI (SCSI) model, and Manifold Optimization (MO). In \cite{Nosra}, the authors present a survey of channel estimation techniques in RIS environments together with ways to improve the overall training process by introducing infrequent RIS coefficient updates through the SCSI model. %
Reference \cite{Li_man} on MO presents the application of a Conjugate Gradient (CG) algorithm \cite{Boumal,Absil} that significantly reduces the cross-UE interference, where UE stands for User Equipment, thus increasing the throughput, and offering high gains over a non-MO benchmark system. In \cite{Schoeber_MO}, a CG Riemannian Manifold approach is employed to optimize the $\mathrm{SNR}$ gain at the UE. The authors show that MO performs much better than a Fixed Point Iteration (FPI) method. More recently, in \cite{LEE_RIS}, the authors make use of MO in an Integrated Sensing and Communication (ISAC) system and show significant improvement in the sum rate (SR). Many papers, including \cite{Nosra,SCSI_1, SCSI_2, TTS, LIS_SGD, TTS_2}, have employed the SCSI model due to its capability to calibrate the optimizing RIS coefficients only once for each frame interval. This approach is also adopted here and explained in more detail in Section II.

We further note several closely related, more recent lines of work on RIS-aided beam management. Angle-map-based beam alignment techniques for RIS-aided mmWave networks \cite{R1_ANGLE_MAP} address per-link beam training rather than the frame-level statistical optimization pursued here. Joint active and passive beamforming with sensing-assisted discrete phase shifts has also been studied for dual-RIS ISAC systems \cite{R2_DUAL_RIS_ISAC}, and a broader survey of beam-management techniques for mmWave and THz communications toward 6G is given in \cite{R3_BEAM_SURVEY}. These works largely focus on per-slot or per-frame beam-training procedures for a given RIS/array architecture, whereas SMRO instead removes the need for per-slot beam (re-)acquisition entirely by exploiting frame-level statistical CSI. In addition, emerging reconfigurable-hardware paradigms complementary to RIS are being explored for 6G, notably Stacked Intelligent Metasurfaces (SIM) \cite{SIM_SPHERICAL,SIM_NEARFIELD} and Fluid Antenna Systems (FAS) \cite{FAS_CELLFREE}, which reconfigure the propagation or antenna response directly in the wave or spatial domain; extending the frame-level statistical-optimization principle behind SMRO to such architectures is an interesting direction for future work. SIM cascades multiple programmable metasurface layers to perform beamforming directly in the electromagnetic wave domain, reducing the need for digital processing and radio-frequency chains, while FAS reconfigures the position of the radiating element within a prescribed region to exploit spatial diversity. In both cases, as in SMRO, the reconfigurable elements are natural candidates for being configured once per frame from statistical CSI rather than on a per-slot basis.

The vast majority of RIS optimization papers use Maximum Ratio Transmission (MRT) to determine the Base Station (BS) beamformer, ${\mathbf f}$, because it aims to maximize the instantaneous received ${\mathrm{SNR}}$ gain over ${\mathbf f}$ slot-to-slot, i.e., it is an optimal method. However, to achieve this goal, MRT requires per-slot Instantaneous Channel State Information (ICSI), i.e., channel estimates that are acquired at the beginning of each coherence interval (slot) of a frame (Fig. 1). Due to its per-slot ICSI requirement, MRT poses three main issues: a) the system needs significant processing power and overhead signaling in order to acquire this ICSI \cite{Lee_EST,Schoeber_RIS_EST} and determine a new beamformer in each coherence interval, b) in realistic scenarios, ICSI errors result in loss of performance, and c) in order to acquire per-slot ICSI, MRT needs to use extra system signaling overhead (OH), which leads to a throughput loss. In this paper, we propose a new method, Stochastic Maximum Ratio Optimization (SMRO) that circumvents the MRT-encountered issues. We show that SMRO possesses the following important advantages: a) it is better in performance than MRT under perfect channel estimation, b) it significantly outperforms MRT under channel estimation errors, and c) it is much simpler to implement because it does not require per-slot ICSI during data transmission since it employs a single beamformer for the entire frame.\footnote{Actually, a single beamformer can be used for many frames, as our results show.} We stress that SMRO is not entirely CSI-free: it still uses $K_{ch}$ estimated channel samples during the training phase at the beginning of each frame (Fig. 1). What SMRO eliminates is the need to re-acquire ICSI and re-optimize the beamformer on a per-slot basis during data transmission, as MRT does; SMRO instead acquires channel information once per frame and reuses it for the entire $N_s$-slot data phase.

The contributions of this paper can be summarized as follows:
\begin{enumerate}
\item It shows that theoretically the performance of SMRO is asymptotically equivalent to that of MRT for a large number of RIS elements $N$, although SMRO employs a fixed beamformer determined without per-slot ICSI; we further derive the exact finite-$N$ performance gap between the two schemes and show that it vanishes relative to the dominant $O(MN^2)$ gain term as $N$ grows. As a result, SMRO is a much simpler technique than MRT. 
    \item It proposes a practical, but quite innovative Riemannian Stochastic Gradient Descent (RSGD) technique that achieves performance very close to the optimum, while simultaneously achieving a high QoS, very good testing performance, and fast convergence.
    \item It shows that under channel estimation errors, SMRO significantly outperforms MRT on both ${\mathrm{SNR}}$ gain and Quality of Service (QoS), based on our numerical results.
\end{enumerate}

\underline{Notation:} We use small bold letters for vectors, capital bold letters for matrices. ${\mathbf A}^T$, ${\mathbf A}^H$, and ${\mathbf A}^*$, denote the transpose, Hermitian conjugate, and complex conjugate of matrix ${\mathbf A}$, respectively. The Kronecker delta function is denoted as $\delta_n$. ${\mathbf A}\otimes {\mathbf B}$ represents the Kronecker product of matrices ${\mathbf A}$ and ${\mathbf B}$, while ${\mathbf v}\odot {\mathbf A}$ represents the column-Hadamard product of vector ${\mathbf v}$ with matrix ${\mathbf A}$. The trace of a square matrix ${\mathbf A}$ is denoted by $\mathrm{tr}({\mathbf A})$. We use $\nabla f({\mathbf v})$ to denote the Euclidean gradient of function $f({\mathbf v})$ evaluated at ${\mathbf v}$. The symbol $||{\mathbf v}||$ denotes the $l_2$ norm of the complex vector ${\mathbf v}$ and $|z|$ is the magnitude of complex number $z$. Finally, for a size $m\times 1$ discrete-time vector random process, we use ${\mathbf x}(k)$ for its random vector notation at time $k$, a positive integer with $k\geq 1$, of size $m\times 1$, then we use ${\mathbf x}$ for its generic value during time $k$ ($k\geq 1$). Other, more specialized notations are introduced throughout the paper.

\section{{S}YSTEM {M}ODEL {A}ND {P}ROBLEM {S}TATEMENT}
\subsection{System Model Description}
The SCSI model that is adopted here capitalizes on the fact that the spatial channel model parameters defined by Angle-of-Arrival (AoA) and Angle-of-Departure (AoD), for both BS-to-RIS and  RIS-to-UE links, vary orders of magnitude slower than the channel coherence time duration, $T_{s}$ \cite{TIME_SCALE_MODEL_1, TIME_SCALE_MODEL_2}. We call this behavior Double Time Scale (DTS). For simplicity, we call time coherence intervals slots. Within each frame of duration $T_{FRAME}$, there exist $K_{ch}$ utility slots in the beginning used for training, followed by $N_s\gg1$ data transmission slots (Fig. 1). All slots in a frame share the same spatial channel parameters, thus allowing for easier estimation and optimization of parameters. 
Furthermore, the spatial channel parameters of the BS-to-RIS link vary many orders of magnitude slower than those of the RIS-to-UE link, which remain constant for only a single frame. In other words, both the BS and the RIS are assumed to have fixed positions, so they do not possess any significant mobility over quite long time intervals that span a large number of frames, while the UE is assumed to independently change position with each new frame. We call this type of behavior Double Spatial Scale (DSS). Our Stochastic Optimization (SO) methods exploit both DTS and DSS. For all methods studied, training takes place over the $K_{ch}$ slots at the beginning of the frame, followed by a single optimization of the RIS phase calibration vector ${\mathbf w}$ per frame.\footnote{With MRT, a slot-to-slot optimization of ${\mathbf w}$ is theoretically possible due to the available per-slot ICSI, but it would require sending new RIS phases in every slot, which significantly increases the signaling OH and the complexity of the link.} The methods differ strongly in the BS beamformer determination (Fig. 1): MRT needs a new ${\mathbf f}$, and hence new per-slot ICSI \cite{Lee_EST,Schoeber_RIS_EST}, in each of the $N_s$ data slots, whereas SMRO uses a single ${\mathbf f}$ for the entire frame. As an example in the lower millimeter-wave (mmWave) band, for a carrier frequency $f_c = 39~{\mathrm {GHz}}$ and pedestrian speeds, $T_{s}=3.2 ~\mathrm{ms}$ \cite{T_COH_REF}; with $N_{total}=K_{ch}+N_s=200$ slots per frame, as in \cite{Schoeber_RIS_EST}, $T_{FRAME}=640~\mathrm{ms}$.\footnote{A higher $N_{total}$ would improve the overall efficiency, but would require a longer $T_{FRAME}$; we therefore conservatively set $N_{total}=200$.} The resulting overhead and throughput of each method are quantified in Section III-E. 
\begin{figure}
\centering
\setcounter{figure}{0}
\vspace{-0 mm}
\includegraphics[height=1.8in,width=3.7in]{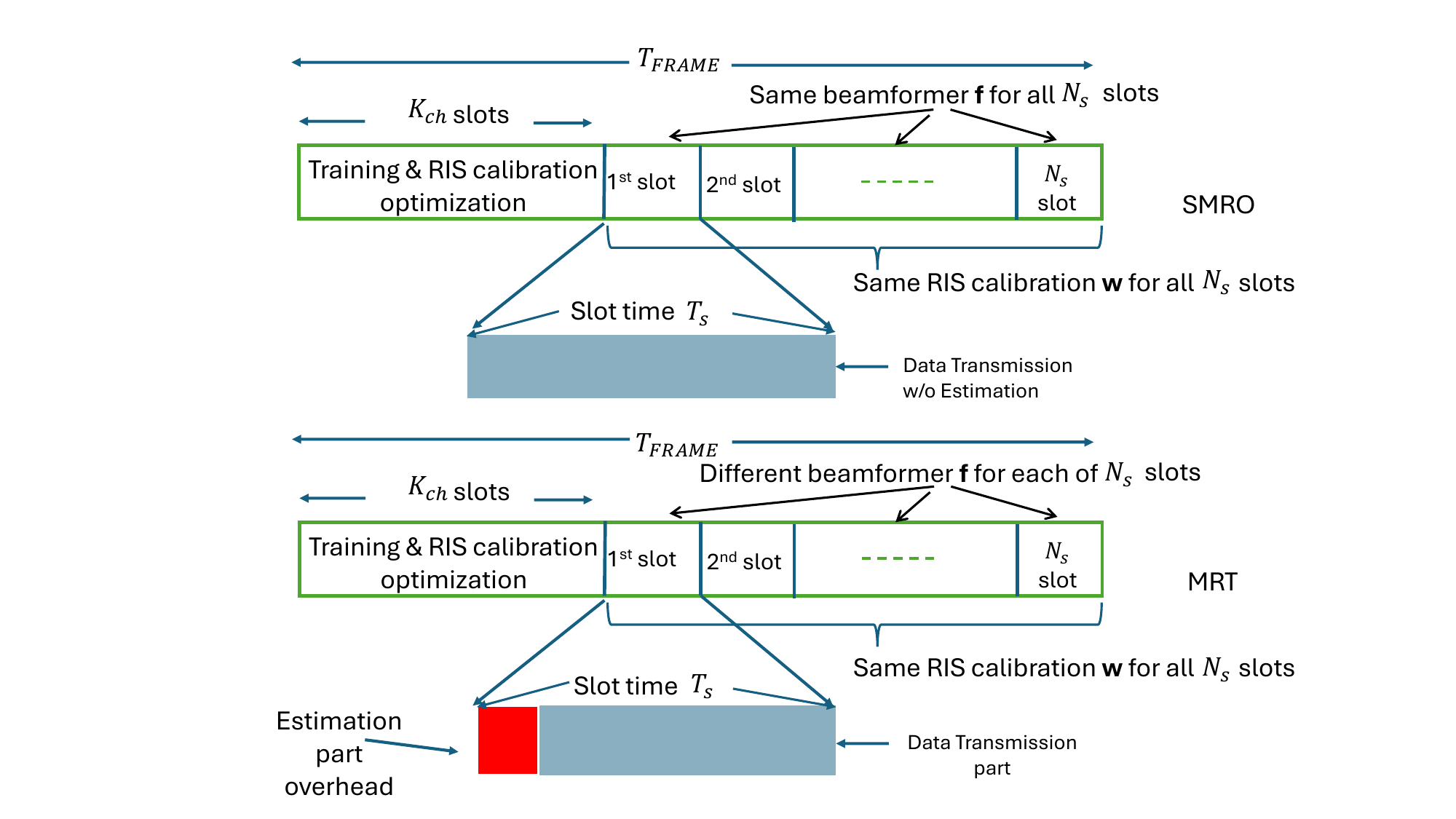}
\caption{Frame structure. Each frame of $N_{total}=K_{ch}+N_s$ slots starts with $K_{ch}$ training slots. SMRO optimizes the beamformer ${\mathbf f}$ once per frame, whereas the MRT-based methods estimate the channel and determine a new ${\mathbf f}$ in every slot. All methods optimize ${\mathbf w}$ once per frame.
}
\end{figure}
In this work, we use at the BS a Uniform Linear Array (ULA) parallel to the ${z}$-axis, and at the RIS a Uniform Planar Array (UPA) placed on the ${yz}$-plane with its left-bottom corner at the origin (Fig. 2). The BS and RIS are both stationary, resulting in quasi-static Line-of-Sight (LOS) channel components (see below) over intervals spanning a large number of frames. 
Consider a BS with $M\geq1$ antennas, an RIS with $N$ elements, %
and a UE with a single antenna. Both the BS-to-RIS and RIS-to-UE channels are formed by including LOS and independent Rayleigh Non-Line-of-Sight (NLOS) components \cite{Nosra}.
An Array Response Vector (ARV) is required for each LOS path on the downlink (see Fig. 2 for a representation of the scenario for the BS-to-RIS link). Let ${\mathbf a}_{B}$, ${\mathbf a}_{BR}$, and ${\mathbf a}_{RU}$ be the ARV for the (transmitting) BS, the (receiving) BS-to-RIS, and the (transmitting)  RIS-to-UE links, during a generic $T_{FRAME}$ interval, respectively.

\begin{figure}
\centering
\setcounter{figure}{1}
\vspace{-0 mm}
\includegraphics[height=2.2in,width=3.8in] {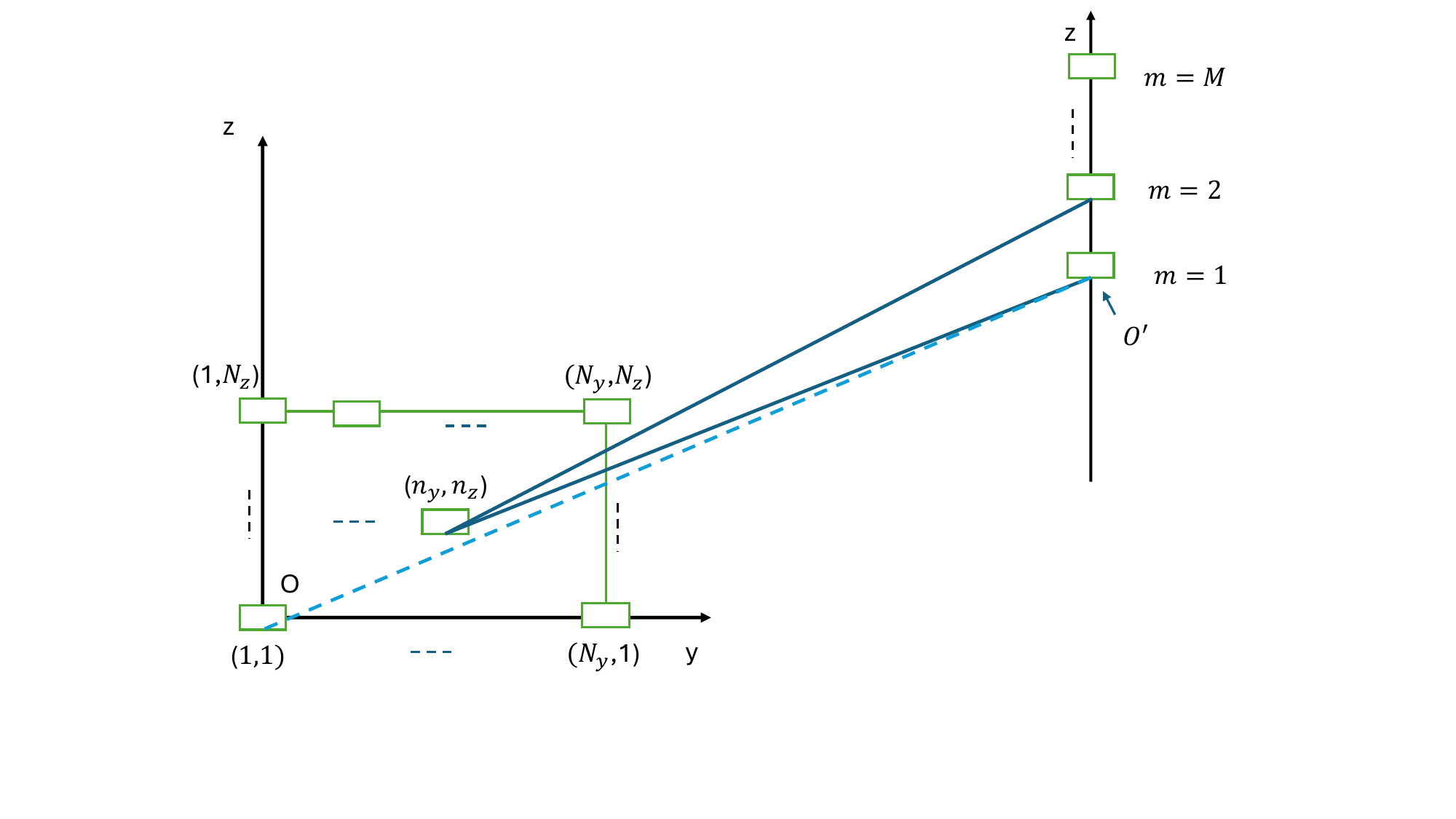}
	\caption{A description of the LOS channel configuration between a BS ULA in $z$-dimension and an RIS UPA on the ${yz}$-plane. Under $d\doteq||\overrightarrow{{OO^{'}}}||\gg \lambda_w$, all direct links between a ULA element and a UPA one become quasi-parallel to the $OO^{'}$ line. This leads to an easier way to express the overall link, since plane wave propagation applies.
}
\end{figure}
Denote the BS-to-RIS AoD ${\theta}_B$ (only zenith angle required due to the ULA array \cite{Schoeber_RIS_EST}), and RIS AoA $[{\theta}_{BR},~{\phi}_{BR}]$ of the BS-to-RIS link, and the RIS AoD of the RIS-to-UE link by $[{\theta}_{RU},~{\phi}_{RU}]$, where $\theta$ and $\phi$ indicate zenith and azimuth angles, respectively. We set a generic ARV equation by $\mathbf{v}_{ARV}(x,n) \doteq [1, \exp(-j\frac{2\pi d}{\lambda_w}x),\cdots,\exp(-j\frac{2\pi d}{\lambda_w}(n-1)x) ]^T$ for $x$ real, $n$ a positive integer, and with $d$ and $\lambda_w$ representing adjacent array element separation distance and wavelength, respectively. Then, provided that the BS is relatively far from the RIS, we can write the ARVs as follows \cite{Schoeber_RIS_EST}: ${\mathbf a}_B(\theta_B) = {\mathbf v}_{ARV}(\cos(\theta_B),M)$, the $z$-axis ARV, ${\mathbf a}_{BR,z}(\theta_{BR}) = {\mathbf v}_{ARV}(\cos(\theta_{BR}),N_z)$, the $y$-axis ARV, ${\mathbf a}_{BR,y}(\theta_{BR},\phi_{BR}) = 
{\mathbf v}_{ARV}(\sin(\theta_{BR})\sin(\phi_{BR}),N_y)$, the $z$-axis ARV, ${\mathbf a}_{RU,z}(\theta_{RU}) = {\mathbf v}_{ARV}(\cos(\theta_{RU}),N_z)$, the $y$-axis  ARV, ${\mathbf a}_{RU,y}(\theta_{RU},\phi_{RU}) = {\mathbf v}_{ARV}(\sin(\theta_{RU})\sin(\phi_{RU}),N_y)$, with $N_y$ and $N_z$ being the vertical and horizontal number of elements on the $y~\text{and}~z$ axes, UPA-type RIS, with $N=N_y N_z$. Then, ${\mathbf a}_{BR} = {\mathbf a}_{BR,y}\otimes {\mathbf a}_{BR,z}$, and similarly for the RIS-to-UE link, ${\mathbf a}_{RU} = {\mathbf a}_{RU,y}\otimes {\mathbf a}_{RU,z}$, due to an equivalent vector representation of the UPA RIS natural Array Response Matrix (ARM), as explained in Appendix~\ref{app_ARM}. Then, for a representative generic frame and slot in the SCSI model \cite{Nosra}, the BS-to-RIS link channel, $\mathbf{H}$, an $N\times M$ matrix, is given as 
\begin{equation}
\mathbf{H} = c_{L,1}{\mathbf a}_{BR} {\mathbf a}_{B}^T + c_{N,1}\mathbf{H}_{N,1}, \label{eq_H}
\end{equation}
where $c_{L,1}=\sqrt{\frac{K_1}{K_1+1}}$, and $c_{N,1}=\sqrt{\frac{1}{K_1+1}}$, and with
$\mathbf{H}_{L,1}\doteq{\mathbf a}_{BR} {\mathbf a}_{B}^T $ and $\mathbf{H}_{N,1}$ being the LOS and NLOS parts of the channel, respectively.\footnote{This is a simple modification of the ULA models presented in \cite{Nosra}, based on a far-field assumption that leads to a plane wave approximation throughout the BS-to-RIS path. However, for completeness, we present an explanation of (\ref{eq_H}) in Appendix~\ref{app_ARM}. A similar argument holds for the RIS-to-UE link.} The RIS-to-UE generic channel $\mathbf{h}$, of size $N\times1$ can be expressed in the same fashion, as 
\begin{equation}
 \mathbf{h}=c_{L,2}{\mathbf a}_{RU} + c_{N,2}\mathbf{h}_{N,2}, \label{eq_h}
 \end{equation}
with $c_{L,2}=\sqrt{\frac{K_2}{K_2+1}}$ and $c_{N,2}=\sqrt{\frac{1}{K_2+1}}$, being the equivalent strengths of the LOS and NLOS components, respectively, and with
$\mathbf{h}_{L,2}\doteq {\mathbf a}_{RU} $ and $\mathbf{h}_{N,2}$ being the LOS and NLOS parts of the channel, respectively, where a similar explanation as for the BS-to-RIS case applies regarding the expression.

We observe that the NLOS parts change slot-to-slot independently (block fading), due to DTS, and that due to DSS, ${\mathbf s} \doteq [\theta_{RU},\phi_{RU}]^T$ changes independently frame-to-frame. We further assume that a constant, but arbitrary probability density function (pdf), $f_{\mathbf s}({\mathbf s})$, with support ${\cal S}_{\mathbf s}$, controls the behavior of ${\mathbf s}$ during each frame, while the other spatial channel parameters remain constant over many frames due to DSS. Then, the sequence of i.i.d. random vectors ${\mathbf s}(k)$, where $k$ is the frame number, with $k\geq 1$, becomes an i.i.d. discrete-time vector random process \cite{yates}. %
On the other hand, due to much lower mobility, ${\mathbf a}_{BR}~\text{and}~ {\mathbf a}_{B}$ vary on a much slower scale, e.g., they remain  essentially constant. The NLOS parts comprise independent Circularly Symmetric Complex Gaussian (CSCG) random variables (r.v.s) of mean zero and variance one, i.e., the fading is Rayleigh. Furthermore, the generic random cascaded channel is written as
${\mathbf H}_c = {\mathbf h} \odot {\mathbf H}$.\footnote{An explanation of the ${\mathbf H}_c$ expression is given in Appendix~\ref{app_ARM}.} %
The corresponding reception model becomes
\begin{equation}
y ={\mathbf w}^H \mathbf{H}_{c}{\mathbf f} x + n, 
\end{equation}
where $x$ is an input symbol of unit power,\footnote{Since ${\mathrm{SNR}}$ gain is our focus for optimization, the unit power assumption can be made without loss of generality (WLOG).} $n$ is a noise sample from a CSCG r.v. of mean zero and variance $\sigma_n^2$, ${\mathbf f}$ is the $M\times1$ size beamformer vector with norm $||{\mathbf f}||=1$ due to a power constraint, and ${\mathbf w}$ is the size $N\times 1$ RIS phase calibration vector. Thus, ${\mathbf f}$ is on the $M-1$ dimensional complex manifold sphere, a manifold denoted by ${\cal S}^{M-1}({\mathbb C})$ \cite{Boumal}. On the other hand, for passive RIS, the magnitude of each element in ${\mathbf w}$ is one, thus ${\mathbf w}$ is on the product of the complex unit circle manifold of size $N$ \cite{Boumal}, denoted by ${\cal UC}^N$. We offer the following remarks.
\begin{remark}
The spatial channel parameters are fully captured by ${\mathbf a}_B$, ${\mathbf a}_{BR}$, and ${\mathbf a}_{RU}$, which remain constant within a frame due to DTS. Among them, only ${\mathbf a}_{RU}({\mathbf s})$ changes from frame to frame, due to DSS, so that the process ${\mathbf a}_{RU}({\mathbf s}(k))$, $k\ge 1$, is i.i.d., hence strictly stationary and ergodic.
\end{remark}
\begin{remark}
During the data transmission phase, there are $N_s$ independent local realizations of ${\mathbf H}_c$ in each frame, one per slot, due to ${\mathbf H}_{N,1}$ and ${\mathbf h}_{N,2}$; they all share the same spatial parameters. MRT per-slot ICSI acquisition requires estimating all of them.
\end{remark}
A parameter is called local if it pertains to a single frame, i.e., it is conditioned on ${\mathbf s}$, and global if it accounts for all values of ${\mathbf s}$, e.g., by averaging. Although we use the generic cascaded channel notation ${\mathbf H}_c$ below, the results hold for every slot of a frame, since the local channels in different slots are i.i.d. given ${\mathbf s}$.
\subsection{Current Solution through MRT: Description and Issues}

MRT maximizes the instantaneous gain over ${\mathbf f}$ slot by slot, based on per-slot ICSI, by selecting ${\mathbf f}_{opt}^{(MRT)} = \frac{ \mathbf{H}_{c}^H{\mathbf w}}{|| \mathbf{H}_{c}^H{\mathbf w} ||}$ \cite{Schoeber_MO}; i.e., in each frame, the $N_s$ realizations of ${\mathbf H}_c$ must be estimated and ${\mathbf f}_{opt}^{(MRT)}$ updated in every slot. The corresponding local maximum average gain for MRT becomes
\begin{equation}
\begin{split}
 G_{p,max}^{(MRT)}=& \max_{{\mathbf w}\in{\cal UC}^N({\mathbb C})}\\
&\mathbb{E}\{ {\mathbf w}^H \mathbf{H}_{c} \mathbf{H}_{c}^H {\mathbf w}|{\mathbf s}\}
\end{split}
\label{eq_orig}
\end{equation}
Although $G_{p,max}^{(MRT)}$ is in principle a function of ${\mathbf s}$, the results below show that it is constant over ${\mathbf s}$, so we omit ${\mathbf s}$ from it. For a ULA RIS, the optimizing ${\mathbf w}$ in the MRT case is ${\mathbf w}_{MRT} ={\mathbf a}_{RU}\odot {\mathbf a}_{BR},$ resulting in $G_{p,max}^{(MRT)} = c_{L,1}^2c_{L,2}^2MN^2 + (1-c_{L,1}^2c_{L,2}^2)MN$ \cite{LIS_SGD}; we generalize this result to a UPA RIS. Thus, even with ideal per-slot ICSI, MRT presents two problems: a) it needs accurate estimation of $N_s$ channels per frame, which is difficult in high-data-rate applications, and b) the associated overhead reduces the throughput (Section III-E).
\subsection{Proposed Improvement through SMRO}
We now introduce
SMRO, which optimizes the local average gain for a frame, jointly over ${\mathbf f}$ and ${\mathbf w}$, using the product manifold
${\cal UC}^N({\mathbb C})\times{\cal S}^{M-1}({\mathbb C})$. Thus, both ${\mathbf f}$ and ${\mathbf w}$ are determined once in each frame, from the $K_{ch}$ training channel samples, by exploiting frame-level Statistical CSI (S-CSI), in other words, information that pertains to the statistical properties of ${\mathbf H}_c$, rather than per-slot ICSI. This S-CSI remains constant over all slots in a frame. The corresponding local maximum average power gain can be determined as 
\begin{equation}
\begin{split}
G_{p,max}^{(SMRO)} = & \underset{{({\mathbf w},{\mathbf f})}~{\in}~{\cal UC}^N({\mathbb C})\times{\cal S}^{M-1}({\mathbb C})}{\text{maximize}}
\mathbb{E}\{ {\mathbf w}^H \mathbf{H}_{c}{\mathbf f}\\
& \times{\mathbf f}^H \mathbf{H}_{c}^H {\mathbf w}|{\mathbf s}\},
\label{eq_DPOS}
\end{split}
\end{equation}
which represents an MO problem over the product manifold ${\cal M}= {\cal UC}^N({\mathbb C})\times{\cal S}^{M-1}({\mathbb C})$.\footnote{Problem (\ref{eq_DPOS}) is more complex than (\ref{eq_orig}), since it optimizes jointly over $({\mathbf w},{\mathbf f})$; however, Section III shows that the optimal ${\mathbf f}$ can be predetermined, reducing it to the dimensionality of (\ref{eq_orig}).}
As for MRT, $G_{p,max}^{(SMRO)}$ turns out to be constant over ${\mathbf s}$, and we omit ${\mathbf s}$ from it.
Although the SMRO problem may seem to include the MRT problem, the two involve different ${\mathbf f}$: SMRO uses a constant ${\mathbf f}$ for the entire frame (Fig. 1), whereas MRT uses a new ${\mathbf f}$ in each slot. In both problems, optimization is performed locally, i.e., frame by frame, as ${\mathbf s}$ varies; Property 4 in Section III shows that these local optimizers, applied frame by frame, are also globally optimal. 
\subsection{ A Few Useful Definitions}
The following definitions are local, i.e., they pertain to a fixed ${\mathbf s}$. We define $G_{p,inst}^{(MRT)}({\mathbf H}_c,{\mathbf w}) \doteq {\mathbf w}^H \mathbf{H}_{c} \mathbf{H}_{c}^H {\mathbf w}$ to be the MRT perfect-estimation instantaneous gain for the composite channel ${\mathbf H}_c$ and RIS phase calibration vector ${\mathbf w}$, and $G_{p,inst}^{(SMRO)}({\mathbf H}_c,{\mathbf w},{\mathbf f}) \doteq {\mathbf w}^H \mathbf{H}_{c}{{\mathbf f}} {\mathbf f}^H \mathbf{H}_{c}^H {\mathbf w}$ to be the corresponding SMRO perfect-estimation instantaneous gain for the composite channel ${\mathbf H}_c$, RIS phase calibration vector ${\mathbf w}$, and BS beamformer ${\mathbf f}$. Both $G_{p,inst}^{(MRT)}({\mathbf H}_c,{\mathbf w})$ and $G_{p,inst}^{(SMRO)}({\mathbf H}_c,{\mathbf w},{\mathbf f})$ have $N_s$ i.i.d. realizations per frame. Similarly, we define the corresponding theoretical average gains, i.e., $G_p^{(MRT)}({\mathbf w})\doteq {\mathbb E}\{G_{p,inst}^{(MRT)}({\mathbf H}_c, {\mathbf w})  \}$ and $G_p^{(SMRO)}({\mathbf w},{\mathbf f}) \doteq {\mathbb E}\{ G_{p,inst}^{(SMRO)}({\mathbf H}_c,{\mathbf w},{\mathbf f})\}$.

Furthermore, for practical utility and as an indicator of the system efficiency, we define two more local theoretical normalized average gains $G_{e,max}^{(MRT)}  \doteq 
\frac{1}{MN^2}G_{p,max}^{(MRT)}$ and $G_{e,max}^{(SMRO)} \doteq \frac{1}{MN^2}G_{p,max}^{(SMRO)}$. In Appendix~\ref{app_Ge}, we show that both $G_{e,max}^{(MRT)}$ and $G_{e,max}^{(SMRO)}$ are $\leq 1$, with equality iff $c_{L,1}=c_{L,2}=1$, i.e., when there is no NLOS part on both BS-to-RIS and RIS-to-UE links. Thus, they represent the theoretically maximum mean efficiency of RIS power gain for each case under study. 
\section{{R}ESULTS}
\subsection{Properties of Maximum Performance under Perfect Channel Estimation for MRT and SMRO}
We present four local properties for the UPA RIS model of Section II: Property 1 gives the theoretical maximum local efficiency of SMRO; Property 2 generalizes the MRT results of \cite{LIS_SGD} to the UPA case; Property 3 shows that the two maximum efficiencies coincide for $N\gg 1$; and Property 4 shows that the local approach, applied frame by frame, is globally optimal. In all properties, we use a fixed ${\mathbf a}_{RU}$, dropping its dependence on ${\mathbf s}$.
\begin{prop}
Upon using an SMRO RIS optimization process, i.e., with a joint optimization over the BS beamformer vector $\mathbf f$ and RIS calibration vector $\mathbf w$, and with a fixed ${\mathbf s}$, the local mean $\mathrm {SNR}$ gain $G_p$ is given by
\begin{equation}
\begin{split}
{G}_p^{(SMRO)}({\mathbf w},{\mathbf f})  %
&= |{\mathbf f}^H{\mathbf a}_{B}^{*}|^2\\
&\times\left(  c_{L,1}^2c_{L,2}^2 |{\mathbf w}^H ({\mathbf a}_{BR}\odot {\mathbf a}_{RU})|^2 
+ c_{L,1}^2c_{N,2}^2N \right)\\
&+c_{N,1}^2N.
\end{split}
\end{equation}
Further,  
the theoretical local maximum average power gain $G_{p,max}^{(SMRO)}$ is given by
\begin{equation}
G_{p,max}^{(SMRO)} = c_{L,1}^2c_{L,2}^2MN^2 +
c_{L,1}^2c_{N,2}^2MN + c_{N,1}^2N,
\label{eq_Gpmax_SMRO}
\end{equation}
achievable for ${\mathbf w}_{opt} = {\mathbf a}_{BR}\odot {\mathbf a}_{RU}$ in ${\cal UC}^N({\mathbb C})$, and ${\mathbf f}_{opt} = {\mathbf a}_B^*/||{\mathbf a}_B||= {\mathbf a}_B^*/\sqrt{M}$ in ${\cal S}^{M-1}({\mathbb C})$. 
\end{prop}
\begin{proof}
Please see Appendix~\ref{app_P1}. 
\end{proof}

\begin{prop}
Upon using an MRT RIS optimization process, i.e.,  ${\mathbf f}_{opt}^{(MRT)} = \frac{ \mathbf{H}_{c}^H{\mathbf w}}{|| \mathbf{H}_{c}^H{\mathbf w} ||}$ for the BS beamformer vector $\mathbf f$, and with a fixed ${\mathbf s}$ and RIS calibration vector $\mathbf w$, the mean $\mathrm {SNR}$ gain $G_p$ is given by
\begin{equation}
\begin{split}
{G}_p^{(MRT)}({\mathbf w})  %
&=c_{L,1}^2c_{L,2}^2 M |{\mathbf w}^H ({\mathbf a}_{BR}\odot {\mathbf a}_{RU})|^2\\ 
& + (1-c_{L,1}^2c_{L,2}^2)MN, \label{eq_almost}
\end{split}
\end{equation}
Further,  
the theoretical local maximum average power gain $G_{p,max}^{(MRT)}$ is given by
\begin{equation}
G_{p,max}^{(MRT)} = c_{L,1}^2c_{L,2}^2MN^2 +
(1-c_{L,1}^2c_{L,2}^2)MN ,
\label{eq_Gpmax_MRT}
\end{equation}
achievable for ${\mathbf w}_{opt} = {\mathbf a}_{BR}\odot {\mathbf a}_{RU}$ in ${\cal UC}^N({\mathbb C})$. 
\end{prop}
\begin{proof}
Please see Appendix~\ref{app_P2}.
\end{proof}
\begin{prop}
The asymptotic power gain efficiency of both {\it MRT} and {\it SMRO} is the same, i.e., for $N\gg 1$, $G_{e,max}^{(SMRO)} \approx G_{e,max}^{(MRT)}$.
\end{prop}
\begin{proof}
Please see Appendix~\ref{app_P3}.
\end{proof}
We stress that Property 3 is an asymptotic ($N\gg1$) statement, not an exact finite-$N$ equivalence. The following corollary quantifies the exact finite-$N$ gap between the two theoretical maxima and shows that it becomes negligible only in a relative sense as $N$ grows.
\begin{corollary}
For any finite $M\geq1$ and $N\geq1$, the theoretical maximum power gains of MRT and SMRO satisfy
\begin{equation}
G_{p,max}^{(MRT)} - G_{p,max}^{(SMRO)} = c_{N,1}^2 N (M-1),
\end{equation}
which is strictly positive whenever $M>1$ and the BS-to-RIS link possesses a nonzero NLOS component (i.e., $c_{N,1}>0$). This finite-$N$ gap grows only as $O(N)$, whereas the dominant term in both $G_{p,max}^{(MRT)}$ and $G_{p,max}^{(SMRO)}$ grows as $O(MN^2)$. Consequently, the relative efficiency gap $G_{e,max}^{(MRT)} - G_{e,max}^{(SMRO)} = c_{N,1}^2(M-1)/(MN)$ vanishes as $N\to\infty$, recovering Property 3, but the two theoretical maxima are not exactly equal for any finite $N$.
\end{corollary}
\begin{proof}
Please see Appendix~\ref{app_C1}.
\end{proof}
Corollary 1 also clarifies how the LOS/NLOS composition of the two links affects SMRO. In (\ref{eq_H}) and (\ref{eq_h}), the LOS components model the dominant single path and the NLOS components model rich multipath scattering, with the Rician factors $K_1$ and $K_2$ interpolating between the two regimes; the numerical results in Section III-F cover weak ($K_1=1$ or $K_2=1$) to strong ($K_1=10$ or $K_2=10$) LOS conditions on each link. Since the gap $c_{N,1}^2N(M-1)$ depends only on the NLOS share of the BS-to-RIS link, the LOS/NLOS composition of the RIS-to-UE link does not affect it. In particular, if the RIS-to-UE link has no LOS path ($c_{L,2}=0$), the coherent $O(MN^2)$ RIS gain is lost for both schemes, since neither average gain then depends on ${\mathbf w}$, and $G_{p,max}^{(SMRO)}/G_{p,max}^{(MRT)} = c_{L,1}^2 + c_{N,1}^2/M$, which remains close to one when the BS-to-RIS link has a strong LOS component. On the other hand, if the BS-to-RIS link has no LOS path ($c_{L,1}=0$), then $G_{p,max}^{(SMRO)}=N$ while $G_{p,max}^{(MRT)}=MN$, i.e., SMRO loses the BS array gain $M$, because its fixed beamformer ${\mathbf f}={\mathbf a}_B^*/\sqrt{M}$ relies on the LOS direction of the BS-to-RIS link. SMRO is therefore best suited to deployments in which the RIS is placed with an LOS link to the BS, which is the regime targeted in this paper, whereas no such requirement is imposed on the RIS-to-UE link.
Note that Properties 1 and 2 give the theoretical maximum values of the local mean $\mathrm {SNR}$ gain $G_p$ for SMRO and MRT, respectively. For the overall optimal values, i.e., the global ones, the following property shows that they coincide under an i.i.d assumption on the ${\mathbf s}(k)$ process. 
\begin{prop}
Under the assumption of an i.i.d ${\mathbf s}(k)$ (with $k\ge 1$) process, the local maxima achieved by Properties 1 and 2 are also the global overall maxima of the mean $\mathrm {SNR}$ gain $G_p$.  Furthermore, the local optimization procedure described in Properties 1 and 2, applied on a frame-to-frame basis, achieves the global maxima possible for MRT and SMRO, respectively. 
\end{prop}
\begin{proof}
Please see Appendix~\ref{app_P4}.
\end{proof}

\begin{remark}
Although from the properties above, the optimizing ${\mathbf w}_{opt}~\text{and}~{\mathbf f}_{opt}$ are determined in closed-form for SMRO and MRT, perfect-estimation of ${\mathbf a}_{RU}$ is elusive because it varies with each new frame, and furthermore, when $N\gg1$ estimation errors in AoD compound to become large \cite{MUSIC} and the OH required becomes also high. However, for SMRO, ${\mathbf f}_{opt} = {\mathbf a}_B^*/||{\mathbf a}_B||= {\mathbf a}_B^*/\sqrt{M}$, thus although ${\mathbf f}$ was set to change frame-to-frame, in reality ${\mathbf f}_{opt}$ remains constant, so SMRO offers a much simpler optimal beamformer determination than MRT.
\end{remark}
\begin{remark}
Vectors ${\mathbf a}_{BR}~\text{and} ~{\mathbf a}_{B}$ are quasi-constant, thus they vary much more slowly than ${\mathbf a}_{RU}$, so that they can be estimated more accurately. Between ${\mathbf a}_{BR}~\text{and}~{\mathbf a}_B$, ${\mathbf a}_B$ is simpler to accurately estimate under $M<N$. In addition, as the optimizing ${\mathbf f}_{opt} = {\mathbf a}_B^*/\sqrt{M}$ for SMRO is independent of ${\mathbf s}$, it is practically constant, and it can be easily estimated with very high accuracy. Therefore, under SMRO, ${\mathbf f}_{opt}$ can be assumed known. However, to be extra careful, we assume throughout an erroneous estimate of  ${\mathbf a}_B$, denoted by ${\hat{\mathbf a}}_B$.
\end{remark}
\begin{remark}
The average and maximum performance of MRT is quite similar for ULA and UPA RIS configurations, i.e., the total number of RIS elements, $N=N_yN_z$, affects the performance in the same way in both cases. %
\end{remark}

Based on these remarks, in order to simplify the complexity of SMRO, we select to use an erroneous estimate ${\hat{\mathbf a}}_B$ to set ${\mathbf f}^{(SMRO)} = \hat{\mathbf f}_{opt}^{(SMRO)} = \hat{\mathbf a}_B^*/\sqrt{M}$, thus reducing the optimization algorithm's dimensionality by converting the problem (\ref{eq_DPOS}) from a problem over ${\cal M}= {\cal UC}^N({\mathbb C})\times{\cal S}^{M-1}({\mathbb C})$ to a problem over ${\cal UC}^N({\mathbb C})$, thus with the same dimensionality as the MRT problem. We use this choice of ${\mathbf f}^{(SMRO)}$ for both training and transmission phases in SMRO. For MRT, based on our previous discussion, 
$\hat{\mathbf f}_{opt}^{(MRT)} = \frac{\hat{\mathbf{H}}_{c}^H{\mathbf w}}{||{\hat{\mathbf{H}}_{c}^H{\mathbf w}}||}$ needs to be determined for each slot. We note that the rest of the unknown parameters for both MRT and SMRO problems, ${\mathbf a}_{RU}$ and ${\mathbf a}_{BR}$, are dealt with by the SO algorithm employed to solve the problems in (\ref{eq_orig}) and (\ref{eq_DPOS}), as described in the next subsection. In other words, no estimation of either ${\mathbf a}_{BR}$, or ${\mathbf a}_{RU}$ is needed. 

\subsection{Proposed Solution}
The closed-form optimizers of Section III-A require ${\mathbf a}_{RU}$, which changes in every frame, and ${\mathbf a}_{BR}$, both of which are very hard to estimate accurately for a large RIS. Instead, we let SO \cite{Bottou_SO_TUTORIAL} ``learn'' the optimal ${\mathbf w}$ in a training phase at the beginning of each frame, from a small set of estimated channels that share the same unknown ${\mathbf a}_{BR}$ and ${\mathbf a}_{RU}$ and differ only in the fast fading; only ${\mathbf a}_B$ is estimated, as explained above. Since fast convergence is desirable, we employ MO, which operates directly on the manifold geometry \cite{Li_man,Schoeber_MO,LEE_RIS}, in the form of an RSGD method with a mini-batch \cite{Bottou_SO_TUTORIAL}. %
A frame of size $N_{total} = 200$ slots is employed, with a small number of $K_{ch}=20$ estimated channels used for training, and with a corresponding  $K_{test}=20$ new channels used for testing. We then average the results across $20,000$ total testing channels. %
An optimized design focused solely on the average ${\mathrm {SNR}}$ gain may not offer a sufficient QoS. Moreover, since actual operation takes place with new channels rather than the training ones, good testing performance requires avoiding overfitting \cite{BISHOP}, and fast, stable convergence is desirable. To meet these goals jointly, we rely on a novel regularization approach. Regularization, well established in machine learning and signal processing \cite{BISHOP}, e.g., Ridge Regression \cite{hastie01} and LASSO \cite{LASSO}, optimizes a main objective together with a second term that achieves additional goals, such as imposing constraints, avoiding overfitting, and accelerating convergence. In the RIS case, the outage probability is a promising QoS criterion, first proposed in \cite{Nosra}.
Thus, from a theoretical standpoint, we aim at solving the following local optimization problem
\begin{equation}
\begin{split}
\underset{{\mathbf w}~{\in}~{\cal UC}^N({\mathbb C})}{\text{minimize}}
&\{\mathrm{P}_{out}^{(\chi)}(\mathbf{w},Th)\\
& + \lambda(1-\mathbb{E}\{{G}_{e,inst}^{({\chi})}({\mathbf H}_c,{\mathbf w})\}) \}
,\label{eq_mix}
\end{split}
\end{equation}
where the possible values of the string $\chi$ are either ``SMRO" or ``RMRT", for SMRO and Regularized MRT (RMRT), respectively. RMRT is an MRT-based method that applies the regularized approach above, i.e., an improved version of MRT; standard MRT is also considered for comparison. Since both use the MRT beamformer, $G_{e,inst}^{(RMRT)}({\mathbf w}) = G_{e,inst}^{(MRT)}({\mathbf w})$. For the outage probability QoS criterion, for a fixed parameter, $Th$ in $(0,1]$ we define the local outage probability parameter ${\mathrm P}_{out}^{(\chi)}({\mathbf w},Th)\doteq {\mathrm P}({ G}_{e,inst}^{(\chi)}({\mathbf H}_c,{\mathbf w}) < Th)$, with $\mathrm{P}$ denoting probability. Since the instantaneous received $\mathrm{SNR}$ of scheme $\chi$ is $\mathrm{SNR}_r MN^2 G_{e,inst}^{(\chi)}$, with $\mathrm{SNR}_r \doteq P_r/\sigma_n^2$ (Section III-E), the outage event $\{G_{e,inst}^{(\chi)}<Th\}$ is equivalent to the rate-outage event $\{\log_2(1+\mathrm{SNR}_r MN^2 G_{e,inst}^{(\chi)}) < \log_2(1+\mathrm{SNR}_r MN^2\, Th)\}$, i.e., ${\mathrm P}_{out}^{(\chi)}({\mathbf w},Th)$ is the probability that the instantaneous achievable rate falls below the target rate $\log_2(1+\mathrm{SNR}_r MN^2\, Th)$; a lower ${\mathrm P}_{out}^{(\chi)}$ therefore directly translates into a more reliable rate guarantee, i.e., a better QoS. In more detail, we use ${G}_{e,inst}^{(RMRT)}({\mathbf H}_c,{\mathbf w})={G}_{e,inst}^{(MRT)}({\mathbf H}_c,{\mathbf w})=(1/MN^2)({\mathbf w}^H {\mathbf H}_{c} {\mathbf H}_{c}^H {\mathbf w}$), ${ G}_{e,inst}^{(SMRO)}({\mathbf H_c,}{\mathbf w})=(1/MN^2)({\mathbf w}^H {\mathbf H}_{c} \frac{{\hat{\mathbf a}}_B^* {\hat{\mathbf a}}_B^T}{M} {\mathbf H}_{c}^H {\mathbf w}$) and $\lambda > 0$ is the regularization parameter. We note that since
$\mathrm{P}_{out}^{(\chi)}({\mathbf w}, Th) = \mathbb{E}\{u(Th-{G}_{e,inst}({\mathbf H}_c,{\mathbf w})) \}$, where $u(\cdot)$ is the unit step function \cite{SIDI_SGD_OUT}, 
we can easily recast the problem in (\ref{eq_mix}) as 
\begin{equation}
\begin{split}
\underset{{\mathbf w}~{\in}~{\cal UC}^N({\mathbb C})}{\text{minimize}}
&\mathbb{E}\{u(Th-{G}_{e,inst}^{(\chi)}({\mathbf H}_c,{\mathbf w}))\\ 
&+ \lambda(1-{G}_{e,inst}^{({\chi})}({\mathbf H}_c,{\mathbf w}))\}
,\label{eq_mix_mod}
\end{split}
\end{equation}
which shows that it is an SO problem. 
\subsection{Practical RSGD Implementation} 
From a practical standpoint, there are two issues in (\ref{eq_mix_mod}) that need to be addressed before we convert this to an actual RSGD problem: a) the expectation in (\ref{eq_mix_mod}) needs to be substituted by a running average over the available training set of estimated channels, ${\cal S}_c$, and b) the step function $u(\cdot)$ is discontinuous at $0$. A typical surrogate for $u(t)$ is the sigmoid function, ${\hat u}(t) = \frac{1}{1+e^{-t}}$, i.e., a smooth surrogate. Training is repeated in every frame, since ${\mathbf s}$ changes from frame to frame. 
The training set of (estimated) channels is denoted by ${\cal S}_c=\{{\hat{\mathbf H}}_c^{(1)},~{\hat{\mathbf H}}_c^{(2)},\ldots,{\hat{\mathbf H}}_c^{(K_{ch})}\}$, stressing that all training channels in ${\cal{S}}_c$ share the same ${\mathbf s}$ due to DTS. In addition, we use ${G}_{e,inst}^{({\chi},l)}({\cal S}_c,{\mathbf w})$ with $\chi$ equal to either ``SMRO" or ``RMRT" for SMRO and Regularized MRT (RMRT), respectively, where $1\leq l \leq K_{ch}$, to denote instantaneous power gain efficiency when a channel sample $\hat{{\mathbf H}}_c^{(l)}$ in ${\cal S}_c$ is randomly selected for use by the RSGD algorithm. In other words, based on the previous part, given the training channel set ${\cal S}_c$, ${G}_{e,inst}^{(RMRT,l)}({\mathbf w})={G}_{e,inst}^{(RMRT)}(\hat{\mathbf H}_c^{(l)},{\mathbf w})={G}_{e,inst}^{(MRT)}(\hat{\mathbf H}_c^{(l)},{\mathbf w})=(1/MN^2)({\mathbf w}^H \hat{\mathbf H}_c^{(l)}(\hat{\mathbf H}_{c}^{(l)} )^H {\mathbf w}$), while ${G}_{e,inst}^{(SMRO,l)}({\mathbf w})= { G}_{e,inst}^{(SMRO)}(\hat{\mathbf H}_c^{(l)},{\mathbf w},{\hat {\mathbf a}}_B^*/{\sqrt M})=(1/MN^2)({\mathbf w}^H \hat{\mathbf H}_{c}^{(l)} \frac{{\hat{\mathbf a}}_B^* {\hat{\mathbf a}}_B^T}{M} (\hat{\mathbf H}_{c}^{(l)})^H {\mathbf w}$). Then, the practical version of (\ref{eq_mix_mod}), that is appropriate for RSGD becomes
\begin{equation}
\begin{split}
& \min_{{\mathbf w}\in{\cal UC}^N({\mathbb C})}\\
&\quad \frac{1}{K_{ch}} \sum_{l=1}^{K_{ch}}\{\hat{u}(Th-{G}_{e,inst}^{(\chi,l)}({\mathbf w})) + \lambda(1-{G}_{e,inst}^{({\chi},l)}({\mathbf w}))\}
\end{split}
\label{eq_mix_moddd}
\end{equation}
Problem (\ref{eq_mix_moddd}) is the standard practical form of an SO problem solved by Stochastic Gradient Descent (SGD) \cite{Bottou_SO_TUTORIAL}, in which the expectation in (\ref{eq_mix_mod}) is replaced by the sample mean over ${\cal S}_c$. It involves $K_{ch}$ objectives, one per training channel, from which RSGD samples randomly in each iteration:
\begin{equation}
f_{obj}^{(\chi,l)}({\mathbf w}) \doteq {\hat u}(Th-{G}_{e,inst}^{(\chi,l)}({\mathbf w})) + \lambda(1-{G}_{e,inst}^{({\chi},l)}({\mathbf w})) \label{eq_final},
\end{equation}
with $1\leq l \leq K_{ch}$. Algorithm 1 presents the RSGD algorithm used for both SMRO and RMRT.
\subsection{Details of the RSGD Algorithm}
In Step 1, $b$ independent random channel samples are drawn from ${\cal S}_c$; in Step 2, the Euclidean gradients of (\ref{eq_final}) at these samples are averaged \cite{Boumal, Absil, Bottou_SO_TUTORIAL}. Using the gradient identity for composite functions \cite{Boumal} (Appendix~\ref{app_grad}), the Euclidean gradient for the $l$th training channel is
\begin{equation}
\begin{split}
\nabla( f_{obj}^{(SMRO,l)}({\mathbf w})) &= -\left(\frac{e^{-(Th-{\hat G}_{e,inst}^{(SMRO,l)}({\mathbf w}))}}{({1+{e^{-(Th-{\hat G}_{e,inst}^{(SMRO,l)}({\mathbf w}))}}})^2}+\lambda\right)\\
&\times{\hat{\mathbf H}}_c^{(l)}\frac{\hat{\mathbf a}_B^*\hat{\mathbf a}_B^T}{M}({\hat{\mathbf H}}_c^{(l)})^H{\mathbf w}
\end{split}
\end{equation}
 for SMRO and
  \begin{equation}
 \begin{split}
{\nabla}(f_{obj}^{(RMRT,l)}({\mathbf w})) &= -\left(\frac{e^{-(Th-{\hat G}_{e,inst}^{(RMRT,l)}({\mathbf w}))}}{({1+{e^{-(Th-{\hat G}_{e,inst}^{(RMRT,l)}({\mathbf w}))}}})^2}+\lambda\right)\\
&\times{\hat{\mathbf H}}_c^{(l)}({\hat{\mathbf H}}_c^{(l)})^H{\mathbf w} 
\end{split}
\end{equation}
for RMRT. Step 3 projects the averaged Euclidean gradient onto the tangent space of ${\cal UC}^N({\mathbb C})$ at the current iterate ${\mathbf w}_q$, which yields the Riemannian gradient ${\mathbf v}_q$; a simplified expression is derived in Appendix~\ref{app_simp}.

Finally, Step 4 updates the iterate with the exponential map \cite{SGD_RIEM_MAN}, i.e., along the minimizing geodesic of ${\cal UC}^N({\mathbb C})$ \cite{Boumal,Absil} at ${\mathbf w}_q$ in the direction $-{\mathbf v}_q$, with step size $\alpha_q>0$ (Fig. 3):
\begin{equation}
{\mathbf w}_{q+1} = {\mathrm{Exp}}_{{\mathbf w}_q}(-\alpha_q {\mathbf v}_q).
\end{equation}
This is the manifold counterpart of a steepest-descent step in Euclidean space, in which the update follows the manifold geometry instead of a straight line. Since ${\cal UC}^N({\mathbb C})$ is the $N$-fold product of the complex unit circle, which is isomorphic to the real sphere ${\cal S}^{1}({\mathbb R})$, its geodesic is the product of the geodesics of its components. Using the geodesic of the real sphere \cite{Boumal}, the $i$th component ($1\leq i \leq N$) of ${\mathrm{Exp}}_{{\mathbf w}}(-\alpha {\mathbf v})$ is
\begin{equation}
{\mathrm{Exp}}_{{ w}[i]}(-\alpha { v}[i]) = \cos(\alpha|{ v}[i]|){ w}[i] - \sin(\alpha|{ v}[i]|)\frac {{v}[i]}{|{{v}}[i]|},
\end{equation}
where $w[i]$ and $v[i]$ are the $i$th components of ${\mathbf w}$ and ${\mathbf v}$, respectively.

\begin{figure}
\centering
\setcounter{figure}{2}
\vspace{-0 mm}
\includegraphics[height=2.0in,width=3in]{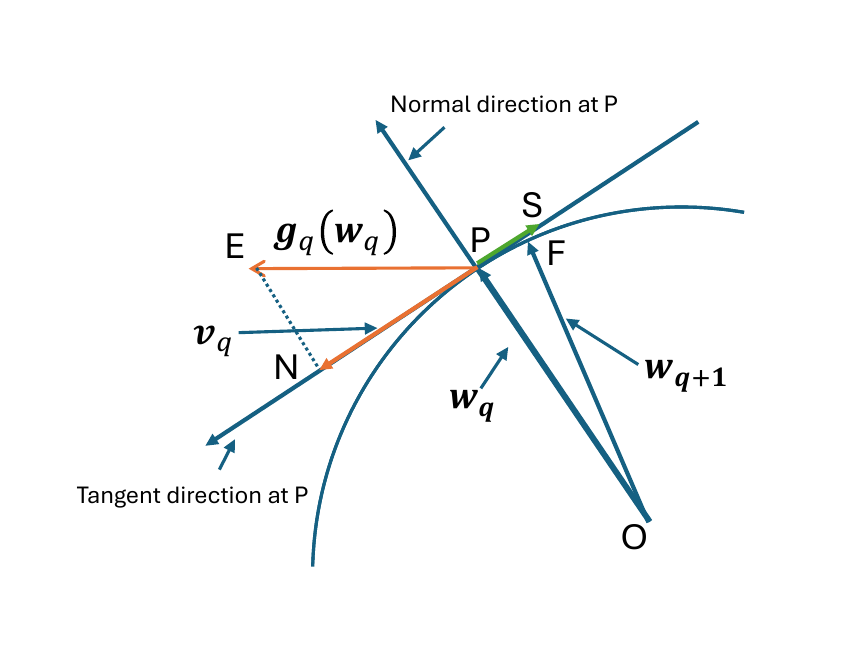}
	\caption{One RSGD iteration $q$ ($1\leq q \leq Q$), shown for a single generic component of ${\cal UC}^N({\mathbb C})$. The averaged Euclidean gradient ${\mathbf g}_q({\mathbf w}_q)$ is projected onto the tangent space at ${\mathbf w}_q$ (point $P$), which gives the Riemannian gradient ${\mathbf v}_q$; the exponential map then gives ${\mathbf w}_{q+1} = \mathrm{Exp}_{{\mathbf w}_{q}} (-\alpha_q{\mathbf v}_q)$, with $\overrightarrow{PS} = -{\alpha}_q \overrightarrow{PN}$.
}
\end{figure}

 \begin{algorithm}
    \caption{RSGD}
    \label{RSGD}
    \begin{algorithmic} %
    \Statex \textbf{Initialize:} Initialize ${\mathbf w}_1$ on ${\cal UC}^N({\mathbb C})$, set iteration number $Q$, step size sequence $\alpha_q$, batch size $b$, and $\chi = \mathrm{``SMRO"} ~\text{or}~ \mathrm{``RMRT"}$ %
    \Statex  \textbf{Iterate:} for $q=1,2,\ldots,Q$, do: 
               \State \textbf{Step 1:} select $b$ indices $I_{q,b}= \{i_{q1}, i_{q2},\ldots, i_{qb}$ \} uniformly randomly from $\{1,2,\ldots,K_{ch}\}$;
               \State \textbf{Step 2:} compute ${\mathbf g}_{q}({\mathbf w}_q) = \frac{1}{b} \sum_{l~\text{in}~{\cal I}_{q,b}}\nabla f_{obj}^{(\chi,l)}({\mathbf w}_q)$;
               \State \textbf{Step 3:} determine ${\mathbf v}_q = 
                   j\operatorname{Im}({\mathbf g}({\mathbf w}_q)\odot{\mathbf w}_q^*)\odot{\mathbf w}_q$;
               \State \textbf{Step 4:} determine update  ${\mathbf w}_{q+1} = \mathrm{Exp}_{{\mathbf w}_q}(-\alpha_q{\mathbf v}_q)$;
     \Statex \textbf{End}
    \Statex \textbf{Output:} ${\mathbf w}_{opt}={\mathbf w}_{Q+1}$
    \end{algorithmic}
\end{algorithm}
We remark that RMRT (and MRT) has one more source of estimation error than SMRO, besides the training one, introduced as follows: During reception at the UE, in the transmission phase, i.e., after training, there is a receiving mismatch given by 
\begin{equation}
{\hat G}_{e,inst}^{(RMRT)} = \left(|({\mathbf w}^H{\mathbf H}_{c,inst} {\hat{\mathbf  H}}_{c,inst} {\mathbf w}|/|{\hat{\mathbf  H}}_{c,inst} {\mathbf w}|\right)^2, 
\end{equation}
that is the observable RMRT gain during each slot, resulting in additional loss. Similar results hold for MRT upon using the corresponding ${\hat G}_{e,inst}^{(MRT)}$ definition.

To avoid any ambiguity, we explicitly summarize the algorithmic distinction between the theoretical MRT optimum, the practical MRT baseline used in Section III-F, and RMRT. (i) The theoretical MRT optimum (Property 2) assumes perfect per-slot ICSI and uses the closed-form optimizers ${\mathbf w}_{opt}={\mathbf a}_{BR}\odot{\mathbf a}_{RU}$ and ${\mathbf f}_{opt}^{(MRT)}={\mathbf H}_c^H{\mathbf w}/||{\mathbf H}_c^H{\mathbf w}||$, with no regularization; it serves as an upper bound that no estimation-based scheme can exceed. (ii) The practical ``MRT'' baseline used in our simulations also trains the RIS vector ${\mathbf w}$ on the same $K_{ch}$ estimated channels, obtained under the $\tau$ error model of Section III-F, but it maximizes only the average gain ${\mathbb E}\{{\hat G}_{e,inst}^{(MRT)}({\mathbf w})\}$, i.e., without the outage term and without the regularizer, using the same RSGD algorithm with the same number of iterations $Q$, batch size $b$, and step-size schedule $\alpha_q$ as SMRO and RMRT; its beamformer ${\mathbf f}$ is recomputed in every slot via the MRT closed form evaluated on the per-slot estimated channel $\hat{\mathbf H}_c$. (iii) RMRT uses the same RSGD machinery (Algorithm 1) as SMRO, with $\chi = \mathrm{``RMRT"}$: the RIS vector ${\mathbf w}$ is trained by minimizing the regularized, outage-aware objective in (\ref{eq_final}), evaluated using the full estimated-channel MRT-type instantaneous gain ${\hat G}_{e,inst}^{(RMRT,l)}({\mathbf w})={\hat G}_{e,inst}^{(MRT,l)}({\mathbf w})$, while the beamformer ${\mathbf f}$ is still recomputed every slot via the same MRT closed form as in (ii). We also emphasize the different channel-information requirements of the three schemes. All three use the same $K_{ch}$ estimated training channels per frame, with the same reliability parameter $\tau$, and the same RSGD training budget ($Q$, $b$, and $\alpha_q$). In addition, \emph{both} MRT and RMRT require a fresh channel estimate in each of the $N_s$ data slots, since both recompute ${\mathbf f}$ in every slot via the MRT closed form, whereas SMRO uses no per-slot channel estimate at all. MRT and RMRT differ only in the objective used to train ${\mathbf w}$ from the $K_{ch}$ training channels: RMRT uses the regularized, outage-aware objective (\ref{eq_final}), whereas MRT maximizes only the average gain, without the regularizer. Hence, both MRT and RMRT operate with strictly more channel information than SMRO, not less, and both incur the per-slot ICSI overhead quantified in Section III-E. The performance gains reported for SMRO under channel estimation errors are therefore attributable to its reduced sensitivity to per-slot estimation error, rather than to an unequal allocation of training or estimation resources across schemes.

\subsection{Overhead and Complexity Analysis}
Before presenting the numerical results, we compare SMRO with RMRT and MRT in terms of pilot overhead, latency, complexity, signaling, and throughput, within the common frame of Section II-A; Table \ref{tab_overhead} summarizes the comparison. All three schemes use the same $K_{ch}$ training channel estimates per frame ($10\%$ of the frame for $K_{ch}=20$, $N_{total}=200$) and train ${\mathbf w}$ from them; each RSGD iteration costs $O(bMN)$ for the batch gradient (Step 2 of Algorithm 1) and $O(N)$ for the projection and exponential-map update (Steps 3--4), i.e., $O(QbMN)$ per frame. MRT and RMRT, however, also estimate the channel and recompute ${\mathbf f}$, at a cost of $O(MN)$, in each of the $N_s$ data slots. For $Q=8$, $b=5$, and $N_s=180$, this amounts to about $40MN$ versus $220MN$ operations per frame, i.e., SMRO requires approximately $5.5$ times fewer operations than MRT and RMRT. Denoting by $p_{OH}$ the fraction of a slot used for this per-slot estimation and by $p_{DT}=1-p_{OH}$ its data part, the data fractions of the frame are $\eta_{SMRO}=N_s/N_{total}$ and $\eta_{RMRT}=\eta_{MRT}=p_{DT}N_s/N_{total}=p_{DT}\eta_{SMRO}$, i.e., $90\%$ versus $72\%$ for $p_{OH}=0.2$. The $K_{ch}$ training slots ($K_{ch}T_s=64$~ms) delay data transmission once per frame; thereafter, SMRO incurs no per-slot estimation, beamformer-update, or signaling latency, whereas MRT and RMRT incur them in every slot. For latency-critical services, $K_{ch}$ can be reduced, at the cost of fewer training samples for RSGD. The resulting effective ergodic spectral efficiency (ESE) of scheme $\chi\in\{\mathrm{SMRO},\mathrm{RMRT},\mathrm{MRT}\}$ is
\begin{equation}
C^{(\chi)} = \eta_{\chi}\,\mathbb{E}\Big\{\log_2\Big(1+\mathrm{SNR}_r\, MN^2 G_{e,inst}^{(\chi)}\Big)\Big\},
\label{eq_erg}
\end{equation}
where $\mathrm{SNR}_r \doteq P_r/\sigma_n^2$, with $P_r$ denoting the received signal power at the UE for a unit power gain, so that $\mathrm{SNR}_r\, MN^2 G_{e,inst}^{(\chi)} = \mathrm{SNR}_r\, G_{p,inst}^{(\chi)}$ is the instantaneous received $\mathrm{SNR}$ of scheme $\chi$, including the RIS power gain $MN^2$, and the expectation is taken over the channel realizations, i.e., $C^{(\chi)}$ is the ergodic throughput. RMRT has the same data fraction as MRT, $\eta_{RMRT}=\eta_{MRT}$, since it also requires per-slot ICSI, but has its own gain $G_{e,inst}^{(RMRT)}$, obtained with its regularized, RSGD-trained ${\mathbf w}$. Figs.~\ref{fig_PSE} and \ref{fig_ESE} in Section III-F below report the PSE, i.e., (\ref{eq_erg}) without the data fraction $\eta_\chi$, and the ESE $C^{(\chi)}$ of the three schemes, respectively.
\begin{table}[ht]
\centering
\caption{Per-frame overhead and complexity of the three schemes.}
\label{tab_overhead}
\footnotesize
\setlength{\tabcolsep}{2pt}
\begin{tabular}{|l|c|c|c|}
\hline
 & SMRO & RMRT & MRT \\
\hline
Training estimates & $K_{ch}$ & $K_{ch}$ & $K_{ch}$ \\
Per-slot estimates & none & $N_s$ & $N_s$ \\
Training of ${\mathbf w}$ & reg. RSGD & reg. RSGD & avg. gain \\
${\mathbf f}$ updates & 1 & $N_s$ & $N_s$ \\
Data fraction $\eta_\chi$ & $\frac{N_s}{N_{total}}$ & $\frac{p_{DT}N_s}{N_{total}}$ & $\frac{p_{DT}N_s}{N_{total}}$ \\[2pt]
\ \ ($p_{OH}=0.2$) & $90\%$ & $72\%$ & $72\%$ \\
Complexity & $O(QbMN)$ & $O((Qb{+}N_s)MN)$ & $O((Qb{+}N_s)MN)$ \\
RIS/${\mathbf f}$ signaling & once & every slot & every slot \\
\hline
\end{tabular}
\end{table}

\subsection{Numerical Results}
Regarding the statistical-CSI RIS designs of \cite{SCSI_1,SCSI_2,TTS,TTS_2}, we note that, by Property 1, $G_p^{(SMRO)}({\mathbf w},{\mathbf f})$ is the average power gain of \emph{any} scheme that keeps ${\mathbf w}$ and ${\mathbf f}$ fixed over the frame. Hence, under the channel model of Section II, the theoretical maximum $G_{p,max}^{(SMRO)}$ in (\ref{eq_Gpmax_SMRO}) upper-bounds the average power gain of every such statistical-CSI design that optimizes the average gain, even with perfectly known channel statistics; for $N\gg1$, its normalized value approaches $c_{L,1}^2c_{L,2}^2$, the dashed line in Figs.~4, 6, 8, and 10. The results below show that SMRO operates close to this bound under channel estimation errors; therefore, no fixed-beamformer statistical-CSI design can achieve a materially higher average power gain, and MRT and RMRT, which exploit per-slot ICSI, constitute the more demanding benchmarks.

We present results for three channel cases: a) $K_1=2$, $K_2=1$, b) $K_1=10,$ $K_2=1$, and c) $K_1=1$, $K_2=10$, which cover weak and strong LOS conditions on each of the two links. We consider the following model of channel errors for a generic cascaded channel ${\mathbf H}_c$ and its estimate $\hat{\mathbf H}_c$ \cite{Caire_EST, Schoeber_THP_TWC},
${\hat{\mathbf H}}_c = \sqrt{1-\tau^2}{\mathbf H}_c + \tau{\mathbf N}_{est}$,
where $0 \leq \tau \leq 1$ is the reliability parameter of the estimate and ${\mathbf N}_{est}$ is an $N\times M$ matrix of independent CSCG elements with mean zero and unit variance. For the MRT case, we use the same model with the same reliability during the per-slot ICSI acquisition phase. Our results consider $\tau = 0,$ i.e., perfect-estimation, or $\tau = 0.3.$ Similarly, to be fair to MRT comparisons, we assume that the estimate for ${\mathbf a}_B$ is given by 
$\hat{\mathbf a}_B = \sqrt{1-\tau_B^2}{\mathbf a}_B + \tau_B {\mathbf n}_B$,
with ${\mathbf n}_B$ being a size $M\times 1$ random vector of CSCG independent elements with mean zero and unit variance. We set $\tau_B=0.1$ when SMRO applies. We present results for SMRO, RMRT, and MRT in all graphs. %

For full reproducibility, Table \ref{tab_hyper} reports, for every figure, the regularization parameter $\lambda$, the step-size schedule $\alpha_q$ (a diminishing schedule $\alpha_q = \alpha_0/(1+\kappa q)$ with $\kappa=30$, which satisfies $\sum_q\alpha_q=\infty$ and $\sum_q\alpha_q^2<\infty$ \cite{SGD_RIEM_MAN,Bottou_SO_TUTORIAL}), the batch size $b$, the number of RSGD iterations $Q$, the outage threshold $Th$, and the initialization of ${\mathbf w}_1$ (a uniform-random point on ${\cal UC}^N({\mathbb C})$); the stopping criterion is the fixed number of iterations $Q$. The batch size $b=5$ balances the variance of the stochastic gradient against the per-iteration cost, given that only $K_{ch}=20$ training samples are available per frame: with $Q=8$ iterations, RSGD evaluates $Qb=40$ sample gradients per frame, i.e., each training sample is used twice on average. The same $\alpha_q$, $b$, and $Q$ are used for all three schemes, SMRO, RMRT, and MRT; $\lambda$ and $Th$ apply only to SMRO and RMRT, since MRT uses neither the regularizer nor the outage term.
\begin{table}[ht]
\centering
\caption{RSGD hyperparameters used to generate Figs.~4--15.}
\label{tab_hyper}
\footnotesize
\setlength{\tabcolsep}{3pt}
\begin{tabular}{|c|c|c|c|c|c|}
\hline
Figs. & $\lambda$ & $\alpha_0$ & $b$ & $Q$ & $Th$ \\
\hline
4--5 & 0.2 & 50 & 5 & 8 & 0.22\\
6--9 & 0.15& 50 & 5 & 8 & 0.30\\
10--11 & 0.1 & 50 & 5 & 8 & 0.30\\
12--14 ($K_1=2$) & 0.2 & 50 & 5 & 8 & 0.22\\
12, 13, 15 ($K_1=10$) & 0.15& 50 & 5 & 8 & 0.30\\
\hline
\end{tabular}
\end{table}
For the case $K_1=2$, $K_2=1$, we present various scenario results for $G_e$ and $P_{out}$ in Figs.~4 and~5, respectively, with varying $M$, and $N=100$ in a square configuration.  The value of $Th=0.22$ is used in running Algorithm 1 with batch size $b=5$ and $Q=8$ iterations. We use the square root of the total RIS elements of a square UPA configuration as the horizontal variable for $P_{out}$ results.
\begin{figure}[ht]
\centering
\setcounter{figure}{3}
\includegraphics[height=1.92in,width=2.8in]{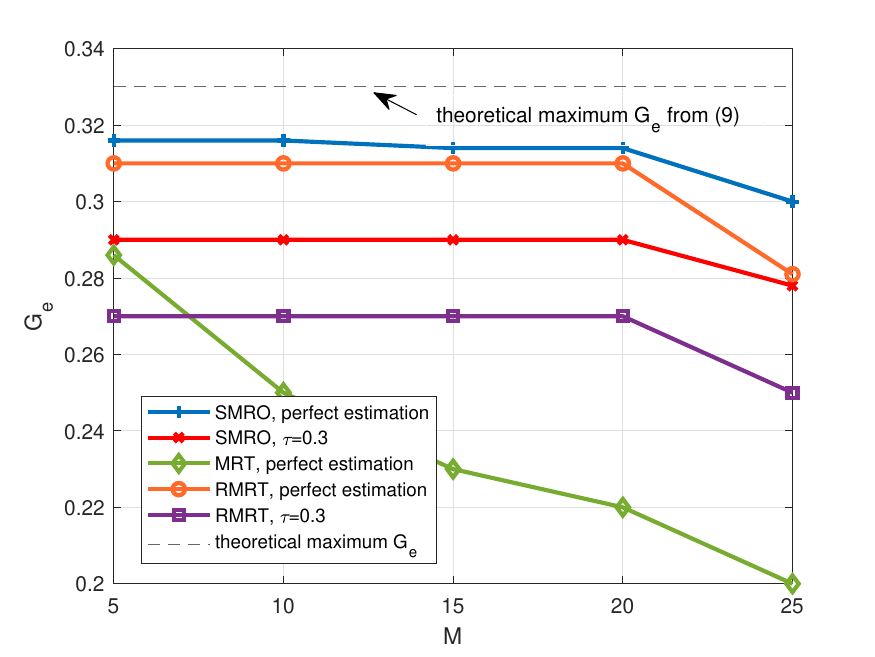}
	\caption{Average power gain $G_e$ performance for $Th=0.22$, with $K_1=2$, and $K_2=1$, for various methods and conditions, as a function of $M$.}
\end{figure}

\begin{figure}[ht]
\centering
\setcounter{figure}{4}
\includegraphics[height=1.92in,width=2.8in]{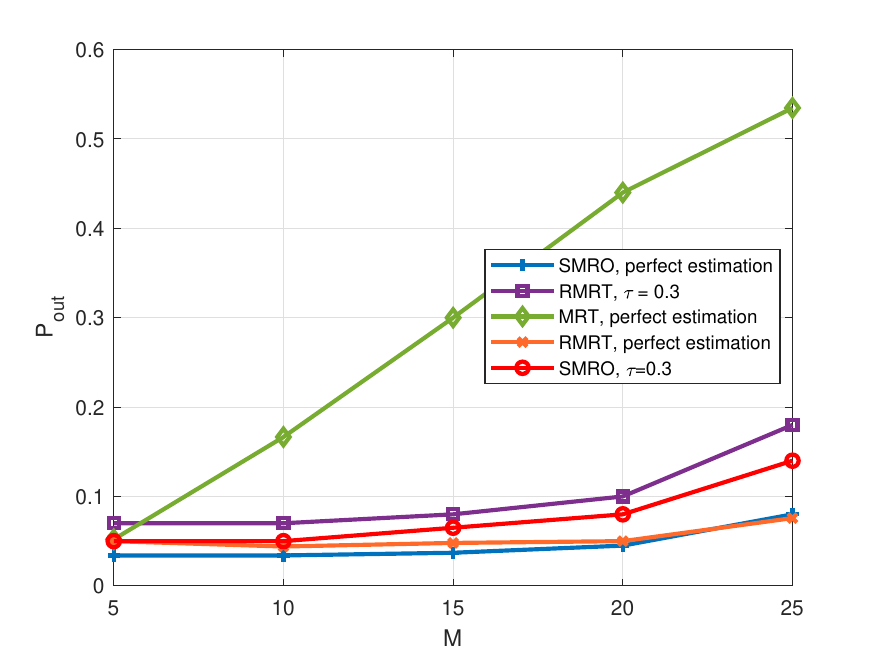}
	\caption{Outage probability performance $\mathrm{P}_{out}$ for $Th=0.22$, with $K_1=2$, and $K_2=1$, under various methods and conditions.}
\end{figure}
We see the superb performance of SMRO over both RMRT and MRT, even for quite significant channel errors at $\tau = 0.3$. Also, notice that RMRT is using the regularized approach, while MRT is not. This shows the importance of the regularizer. Finally, although $\hat{\mathbf a}_B$ uses $\tau = 0.1$ throughout, SMRO shows high resilience, even when $\tau = 0.3$ with $M\geq20$ antennas. This means that SMRO offers a much more stable $G_e$ than RMRT and MRT, offering much higher QoS. We remark that Fig. 5 shows that the QoS for both RMRT and MRT diminishes when $M\geq 15$. 
To better grasp the behavior of the proposed methods, in Fig. 6 and Fig. 7, we present results over $M$ for a $K_1=10,$ $K_2=1$ channel, i.e., with a strong BS-to-RIS LOS component and a weak RIS-to-UE LOS component.
\begin{figure}[ht]
\centering
\setcounter{figure}{5}
\includegraphics[height=1.92in,width=2.8in]{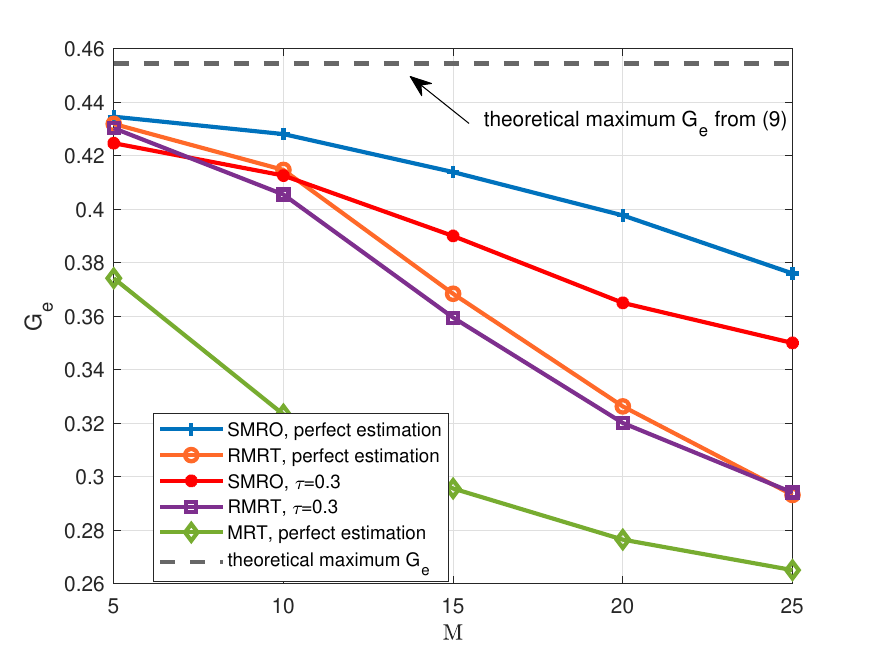}
	\caption{Average power gain $G_e$ performance for $Th=0.30$, with $K_1=10$, and $K_2=1$, for various methods and conditions, as a function of $M$.}
\end{figure}
\begin{figure}[ht]
\centering
\setcounter{figure}{6}
\includegraphics[height=1.92in,width=2.8in]{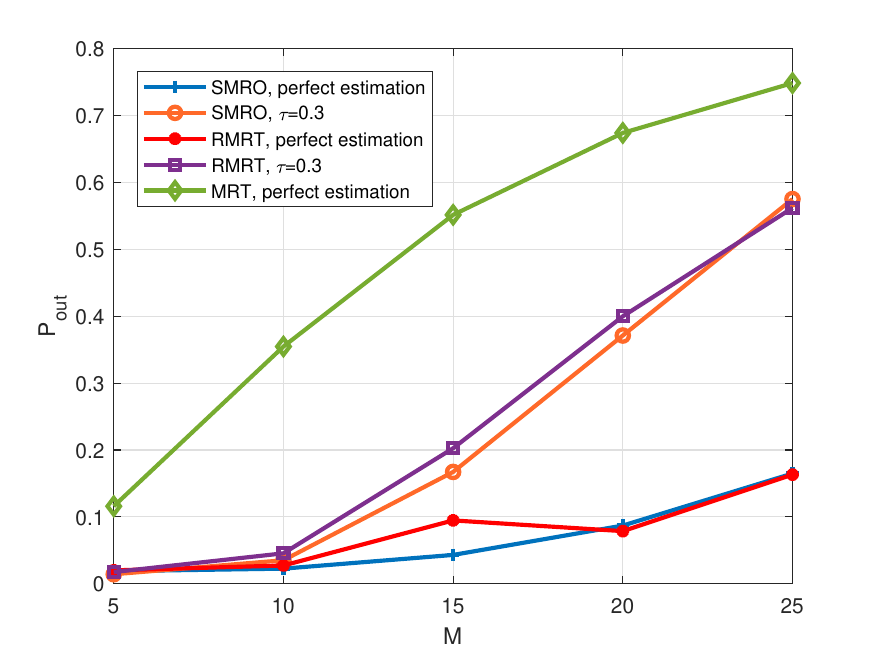}
	\caption{Outage probability performance $\mathrm{P}_{out}$ for $Th=0.30$, with $K_1=10$, and $K_2=1$, under various methods and conditions, as a function of $M$.}
\end{figure}
Both figures show that SMRO significantly outperforms RMRT and MRT in all cases considered, showing performance similar to the previous case, for both $G_e$ and $\mathrm{P}_{out}$. 
The corresponding results over $\sqrt{N}$ are presented in Fig. 8 and Fig. 9. Here, we observe again the performance improvement and robustness offered by SMRO for both $G_e$ and $\mathrm{P}_{out}$. In addition, similarly to the first channel, as $N$ increases one observes that the performance deviates more from its optimal value due to a rapid increase in channel estimation errors.
\begin{figure}[ht]
\centering
\setcounter{figure}{7}
\includegraphics[height=1.92in,width=2.8in]{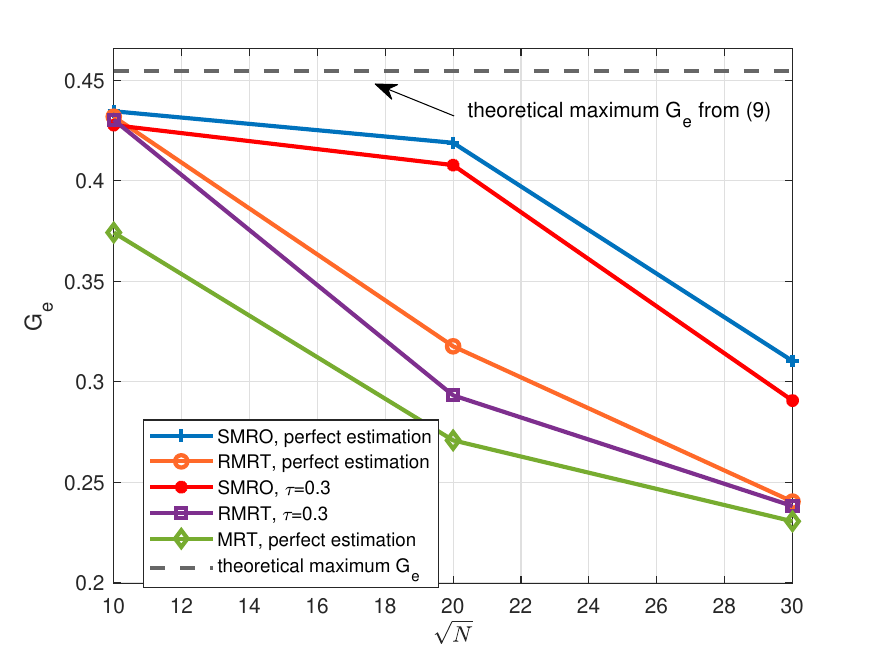}
	\caption{Average power gain $G_e$ performance for $Th=0.30$, with $K_1=10$, and $K_2=1$, for various methods and conditions, as a function of $\sqrt{N}$.}
\end{figure}
\begin{figure}[ht]
\centering
\setcounter{figure}{8}
\includegraphics[height=1.92in,width=2.8in]{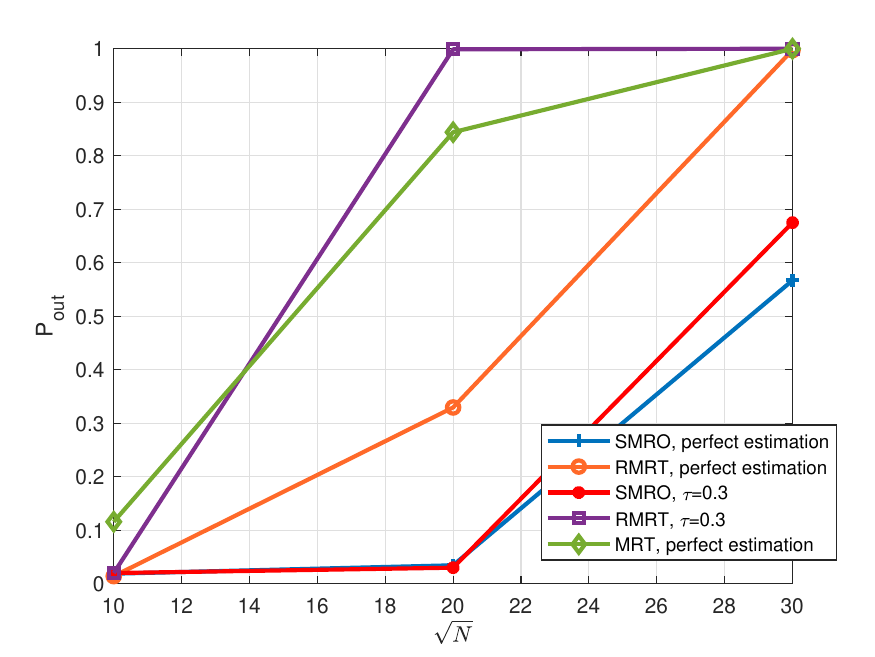}
	\caption{Outage probability performance $\mathrm{P}_{out}$ for $Th=0.30$, with $K_1=10$, and $K_2=1$, under various methods and conditions, as a function of $\sqrt{N}$.}
\end{figure}
In Fig. 10 and Fig. 11, we present results over $M$ for a $K_1=1,$ $K_2=10$ channel, i.e., with a weak BS-to-RIS LOS component and a strong RIS-to-UE LOS component. This case is the reverse of the previous case presented above that uses $K_1=10$, $K_2=1$. The system behavior is still the same with the previous case, however we observe that the $G_e$ performance degradation with each technique gets more graceful, a fact that shows that the importance of a low $K_1$ is less significant than a low $K_2$. 
\begin{figure}[ht]
\centering
\setcounter{figure}{9}
\includegraphics[height=1.92in,width=2.8in]{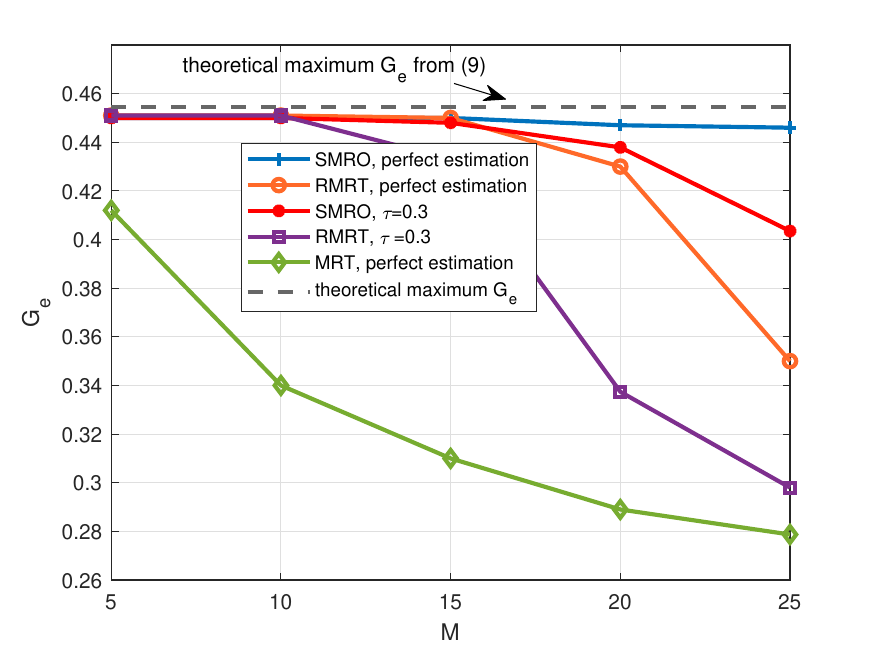}
	\caption{Average power gain $G_e$ performance for  $Th=0.30$, with $K_1=1$, and $K_2=10$, for various methods and conditions, as a function of $M$.}
\end{figure}
\begin{figure}[ht]
\centering
\setcounter{figure}{10}
\includegraphics[height=1.92in,width=2.8in]{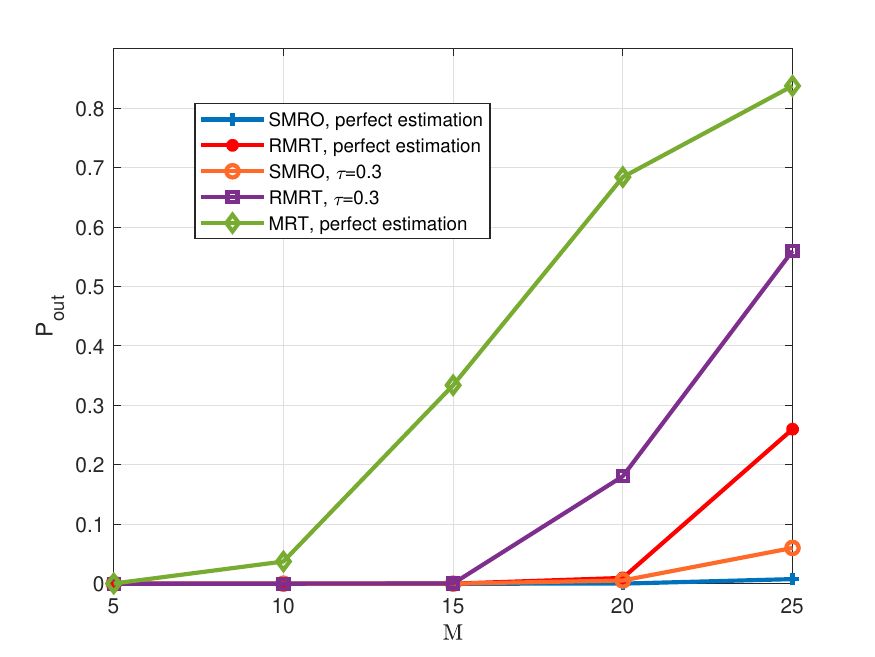}
	\caption{Outage probability performance $\mathrm{P}_{out}$ for $Th=0.30$, with $K_1=1$, and $K_2=10$, under various methods and conditions, as a function of $M$.}
\end{figure}

\begin{figure}[ht]
\centering
\includegraphics[height=1.92in,width=2.8in]{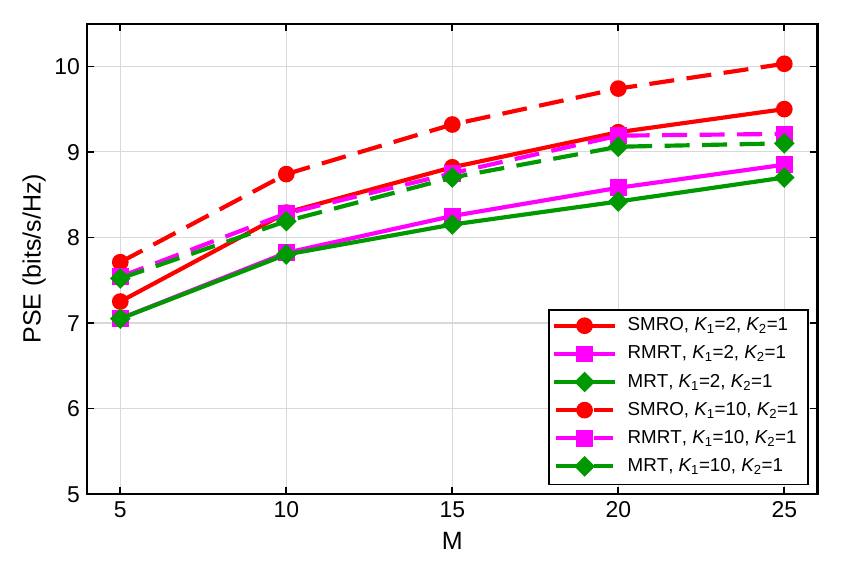}
	\caption{PSE (without overhead) as a function of $M$, for $N=100$ and $\tau=0.3$, with $K_1=2$, $K_2=1$ (solid lines) and $K_1=10$, $K_2=1$ (dashed lines).}
\label{fig_PSE}
\end{figure}

\begin{figure}[ht]
\centering
\includegraphics[height=1.92in,width=2.8in]{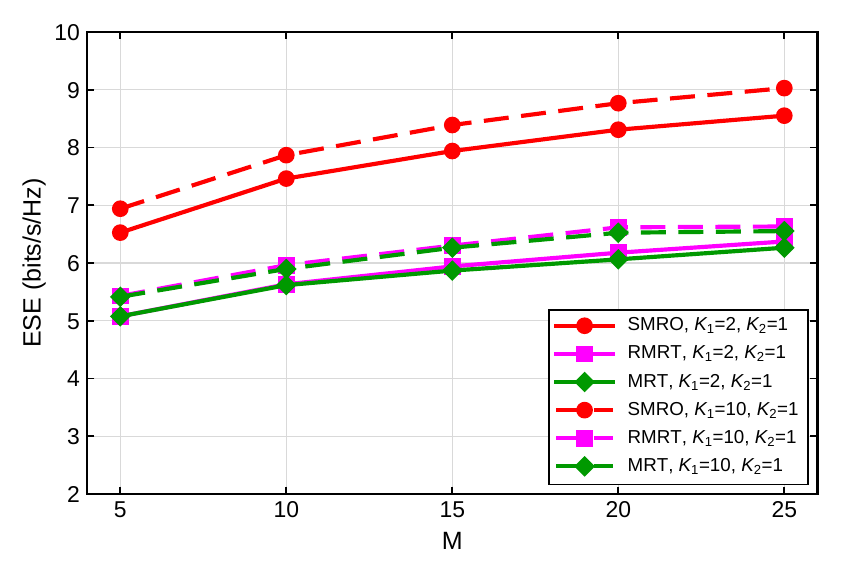}
	\caption{ESE $C^{(\chi)}$ in (\ref{eq_erg}), including overhead ($p_{OH}=0.2$), as a function of $M$, for $N=100$ and $\tau=0.3$, with $K_1=2$, $K_2=1$ (solid lines) and $K_1=10$, $K_2=1$ (dashed lines).}
\label{fig_ESE}
\end{figure}

\begin{figure}[ht]
\centering
\includegraphics[height=1.92in,width=2.8in]{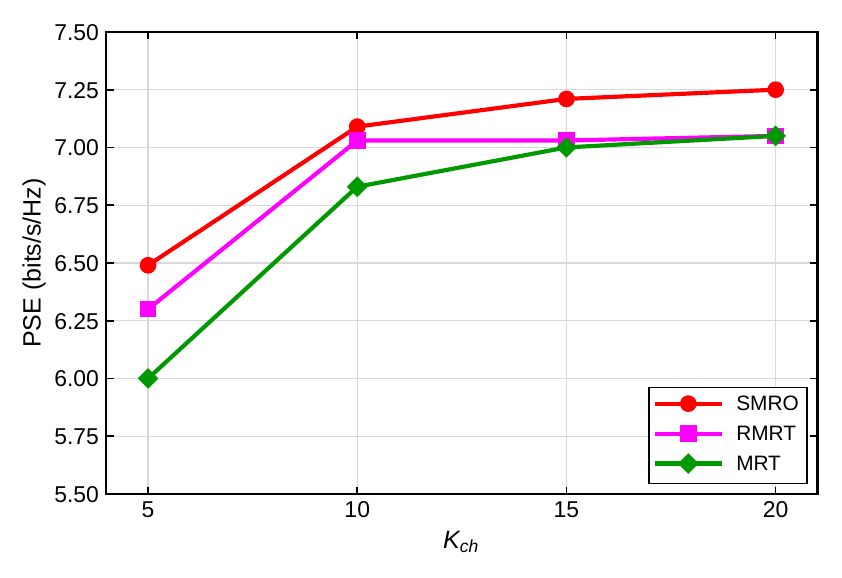}
	\caption{PSE (without overhead) as a function of the number of training channels $K_{ch}$, for $K_1=2$, $K_2=1$, $M=5$, $N=100$, and $\tau=0.3$.}
\label{fig_Kch}
\end{figure}

Figs.~\ref{fig_PSE}--\ref{fig_Kch} use a BS-transmitted power $P_t=5$~dBm, $100$~dB of path and other losses, and a noise power $\sigma_n^2=-75$~dBm, i.e., $P_r=-95$~dBm and $\mathrm{SNR}_r=-20$~dB. Fig.~\ref{fig_PSE} shows the peak spectral efficiency (PSE) ${\mathbb E}\{\log_2(1+\mathrm{SNR}_r MN^2 G_{e,inst}^{(\chi)})\}=C^{(\chi)}/\eta_\chi$, i.e., (\ref{eq_erg}) without the training and per-slot ICSI overhead, as a function of $M$, for $N=100$, $\tau=0.3$, and the channel cases $K_1=2$, $K_2=1$ and $K_1=10$, $K_2=1$. In both cases, SMRO achieves the highest PSE for all $M$, followed by RMRT and MRT. For example, at $M=25$, SMRO achieves $9.50$ and $10.03$ bits/s/Hz for $K_1=2$ and $K_1=10$, respectively, versus $8.85$ and $9.21$ bits/s/Hz for RMRT and $8.70$ and $9.10$ bits/s/Hz for MRT. Moreover, the PSE advantage of SMRO over RMRT grows with $M$, from $0.20$ to $0.65$ bits/s/Hz for $K_1=2$ and from $0.17$ to $0.82$ bits/s/Hz for $K_1=10$, while a stronger BS-to-RIS LOS component increases the PSE of all three schemes. Since $\eta_{SMRO}>\eta_{RMRT}=\eta_{MRT}$, accounting for the overhead through (\ref{eq_erg}) further increases the advantage of SMRO.

Fig.~\ref{fig_ESE} shows the corresponding ESE $C^{(\chi)}$ in (\ref{eq_erg}), which also accounts for the training and per-slot ICSI overhead of each scheme, i.e., the PSE of Fig.~\ref{fig_PSE} scaled by the data fraction of the frame, $\eta_{SMRO}=0.9$ for SMRO and $\eta_{RMRT}=\eta_{MRT}=0.72$ for RMRT and MRT ($p_{OH}=0.2$, Table \ref{tab_overhead}). Because SMRO requires no per-slot ICSI, its advantage now becomes substantial: at $M=25$, SMRO achieves $8.55$ and $9.03$ bits/s/Hz for $K_1=2$ and $K_1=10$, respectively, versus $6.37$ and $6.63$ bits/s/Hz for RMRT and $6.26$ and $6.55$ bits/s/Hz for MRT, i.e., an ESE gain of about $34\%$--$38\%$. For all $M$ and both channel cases, SMRO improves the ESE over RMRT and MRT by approximately $28\%$ or more.

\begin{figure}[ht]
\centering
\includegraphics[height=1.92in,width=2.8in]{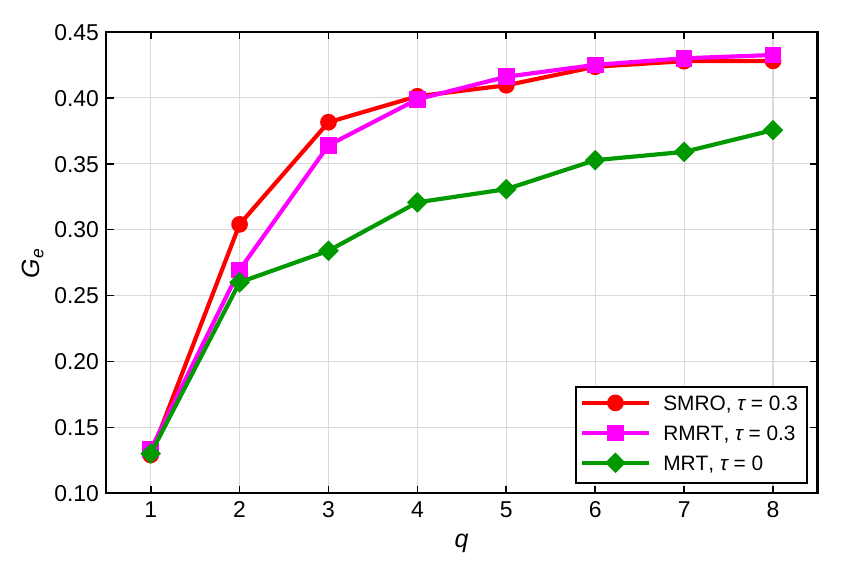}
	\caption{Convergence of the test average power gain $G_e$ with the RSGD iteration $q$, for $K_1=10$, $K_2=1$, $M=5$, and $N=100$, with $\tau=0.3$ for SMRO and RMRT and $\tau=0$ for MRT.}
\label{fig_conv}
\end{figure}

Fig.~\ref{fig_Kch} presents a sensitivity analysis of the PSE with respect to the number of training channels $K_{ch}$, for $K_1=2$, $K_2=1$, $M=5$, $N=100$, and $\tau=0.3$. The PSE of all three schemes increases with $K_{ch}$ and nearly saturates for $K_{ch}\geq 15$; SMRO achieves the highest PSE for every $K_{ch}$. With only $K_{ch}=10$, SMRO already attains $7.09$ bits/s/Hz, i.e., about $98\%$ of its value for $K_{ch}=20$. For very few training channels ($K_{ch}=5$), MRT is the most sensitive scheme, losing $1.05$ bits/s/Hz with respect to $K_{ch}=20$, versus $0.76$ and $0.75$ bits/s/Hz for SMRO and RMRT, respectively. These results support the choice $K_{ch}=20$ and show that $K_{ch}$ can be reduced for latency-critical services (Section III-E) at a modest PSE loss.
Finally, Fig.~\ref{fig_conv} shows the convergence of the test average power gain $G_e$ with the RSGD iteration $q$, for $K_1=10$, $K_2=1$, $M=5$, and $N=100$, with $\tau=0.3$ for SMRO and RMRT and perfect estimation ($\tau=0$) for MRT. SMRO converges fastest, reaching $G_e=0.38$, i.e., about $89\%$ of its final value, within $q=3$ iterations, and is essentially converged for $q\geq 6$; RMRT reaches a similar final value ($0.43$) slightly more slowly. MRT, whose ${\mathbf w}$ is trained without the regularizer, converges more slowly and reaches only $G_e=0.38$ at $q=8$, even with perfect channel estimation. These results confirm that $Q=8$ iterations suffice (Table \ref{tab_hyper}) and are consistent with the role of the regularizer in accelerating convergence. This also explains why SMRO can outperform the practical MRT even under perfect channel estimation: lacking a regularization term, MRT's training of ${\mathbf w}$ converges slowly and, within the same budget of $Q=8$ RSGD iterations, does not reach the Property~2 optimum ${\mathbf w}_{opt}={\mathbf a}_{BR}\odot{\mathbf a}_{RU}$; the gap is therefore due to the training of ${\mathbf w}$, not to the MRT beamformer, and the theoretical MRT optimum remains an upper bound for SMRO. We also verified the sensitivity of SMRO and RMRT to the regularization parameter for $K_1=10$, $K_2=1$, $M=10$, $N=100$, $\tau=0.3$, and $Th=0.30$: for $\lambda\in[0.05,0.5]$, the $G_e$ of SMRO remains between $0.42$ and $0.433$ with ${\mathrm P}_{out}\leq 0.024$, whereas without the regularizer ($\lambda=0$) $G_e$ drops to $0.391$ and ${\mathrm P}_{out}$ rises to $0.073$; the detailed results are omitted for brevity.

\subsection{Model Assumptions and Robustness}
The theoretical development in Section III relies on several simplifying assumptions: independent Rayleigh NLOS fading components, an i.i.d. frame-to-frame spatial parameter process ${\mathbf s}(k)$, quasi-static BS/RIS geometry (DTS/DSS), and far-field array-response models (Appendix~\ref{app_ARM}). In practical deployments, these assumptions may be violated by spatially correlated fading, gradual (rather than i.i.d.) frame-to-frame angular evolution, near-field propagation for electrically large RIS apertures, and the possible presence of a direct BS-to-UE link.

The asymptotic optimality of SMRO, however, does not rely on the independence of the NLOS components. If the NLOS components are spatially correlated, as in, e.g., \cite{TTS}, but remain zero mean and independent of the LOS components, the proofs of Properties 1 and 2 (Appendices~\ref{app_P1} and~\ref{app_P2}) carry over with $\delta_{ij}$ replaced by the corresponding correlation coefficients, and all LOS--NLOS cross terms still vanish. Hence, provided that $c_{L,1}c_{L,2}\neq 0$, the dominant LOS-only term $c_{L,1}^2c_{L,2}^2MN^2$, attained by ${\mathbf w}={\mathbf a}_{BR}\odot{\mathbf a}_{RU}$, remains intact for both SMRO and MRT. The NLOS-dependent terms, however, become ${\mathbf w}$-dependent quadratic forms, which remain $O(N)$ whenever the largest eigenvalue of the NLOS correlation matrix grows slower than $N$, as in typical spatial-correlation models. Consequently, Property 3 continues to hold, but ${\mathbf a}_{BR}\odot{\mathbf a}_{RU}$ is now only asymptotically optimal, and for finite $N$ the optimal RIS vector depends on the correlation. In contrast, since ${\mathbf a}_B$ appears only in the LOS terms, through $|{\mathbf f}^H{\mathbf a}_B^*|^2$, the SMRO beamformer ${\mathbf f}={\mathbf a}_B^*/\sqrt{M}$ of the uncorrelated case remains optimal under correlation across the RIS elements, and asymptotically optimal if the BS antennas are also correlated. SMRO can therefore keep the same ${\mathbf f}$, while RSGD learns ${\mathbf w}$ from the $K_{ch}$ training samples and thus adapts to the correlation without any modification.
Simulations with exponentially correlated NLOS components ($\rho=0.6$), with SMRO keeping the same beamformer $\hat{\mathbf a}_B^*/\sqrt{M}$ as in the uncorrelated case, confirm this: for $K_1=10$, $K_2=1$, $M=10$, $N=100$, $\tau=0.3$, and $Th=0.30$, SMRO attains $G_e=0.405$ and ${\mathrm P}_{out}=0.037$, versus $0.395$ and $0.069$ for RMRT.

For the remaining deviations, in particular temporally correlated angular evolution and near-field propagation, we expect SMRO's advantage over MRT/RMRT to narrow, since the RSGD training relies on the $K_{ch}$ training samples being representative of the statistics that govern the subsequent $N_s$ data slots. Identifying the operating regime (in terms of UE velocity, angular correlation, and RIS aperture size) over which the DTS/DSS assumptions remain a good approximation is an important direction for follow-up work.

\section{{C}ONCLUSIONS}
We have shown that the average performance gain of RIS-aided communications with a UPA RIS can be maximized without per-slot ICSI during data transmission, which can dramatically simplify the system design. Theoretically, the proposed SMRO approach asymptotically achieves, for a large number of RIS elements $N$, the same theoretical maximum average gain as MRT, with an exact finite-$N$ gap of $c_{N,1}^2N(M-1)$ that vanishes relative to the dominant $O(MN^2)$ gain term (Corollary 1), while using a single BS beamformer per frame. The proposed regularized RSGD method, which converges fast, avoids overfitting, and is simple to train, achieves this performance in practice and significantly enhances the QoS and the average gain compared to RMRT and MRT, even under channel estimation errors. %

We also note the scope of the present study and directions for future work. The model considered here targets a single-antenna UE served by a single, effectively static (rank-1) BS beamformer over each frame, which was adopted to isolate, in a tractable setting, the core benefit of removing per-slot ICSI. Extending SMRO to multi-user and/or higher-rank transmission is a natural next step: this would require replacing the single-user average-gain objective in (\ref{eq_DPOS}) with a per-user weighted-sum or max-min average-SNR/SINR criterion, jointly optimized over the RIS vector ${\mathbf w}$ and a set of per-user beamformers on the corresponding product manifold, while accounting for the additional cross-user interference terms that appear once more than one data stream shares the RIS-aided channel. We leave a full multi-user, multi-antenna treatment of SMRO, together with an extension to spatially correlated fading and non-i.i.d. frame-to-frame angular evolution, as future work.

\appendices 

\section{Equation for BS-to-RIS ARM for a UPA Array RIS Configuration and Cascaded BS-to-UE channel}\label{app_ARM}
Denote by ${\mathbf A}_{BR}$ the ARM of size $N\times M$ with a UPA RIS placed at the origin of the Cartesian coordinate system on the $yz$ plane (Fig. 2). We use the $z$-axis for the vertical ARM and the $y$-axis for the horizontal ARM. The BS ULA is deployed along the $z$-axis at any point in the coordinate system. Under the fundamental LOS ARV assumptions and the far-field condition  $d\doteq||\overrightarrow{{OO^{'}}}||\gg \lambda_w$, the AoDs from all elements of the ULA are identical at the BS, and the AoAs across all elements of the UPA RIS are also identical. This is because, based on the large distance between $O$ and $O^{'}$ compared to $\lambda_w$, all direct paths from the BS ULA elements to the RIS UPA elements are quasi-parallel and thus, quasi-parallel to the line connecting the origins of both arrays, $OO^{'}$ (Fig. 2). Then, we can write that the overall LOS response from the $m$th ($1\leq l\leq M$) BS ULA element to the $(n_y,~n_z)$ UPA RIS element ($1\leq n_y \leq N_y$ and 
$1\leq n_z \leq N_z$) becomes 
\begin{equation}
\begin{split}
{ a}_{total}(m,n_z,n_y) &= {\mathbf A}_{BR}(n_y,n_z)a_B(m)\\
&= a_B(m)a_{BR,z}(n_z)a_{BR,y}(n_y) \label{eq_ARM},
\end{split}
\end{equation}
where from Section II, after substitution, we get
\begin{equation}
\begin{split}
{ a}_{total}(m,n_z,n_y) &=
  \exp(-j{\pi}((m-1)\cos(\theta_B)+ (n_z-1) \\
  &\times \cos(\theta_{BR}) 
+ (n_y-1)\sin(\theta_{BR})\\
&\times\sin(\phi_{BR})) ),
\end{split}
\end{equation}
with $1\leq n_y \leq N_y$ and 
$1\leq n_z \leq N_z$, and where for simplicity, we used $d=\lambda_w/2$ for the adjacent element distance for all antennas and the RIS, without loss in generality. We can aggregate all elements of the UPA RIS in an $N\times 1$ virtual ARV vector defined by
${\mathbf a}_{BR} \doteq {\mathbf a}_{BR,z}\otimes {\mathbf a}_{BR,y}$. Now, realizing from (\ref{eq_ARM}) that each $a_B(m)$ (for $1\leq m \leq M$) affects all elements of the ARM in the same way, we can rewrite the overall BS-to-RIS response by using the above vector representations as 
\begin{equation}
{\mathbf A}_{total}={\mathbf a}_{BR} {\mathbf a}_{B}^T,
\end{equation}
as in (\ref{eq_H}). This provides an equivalent matrix representation of the LOS component of the BS-to-RIS link in the SCSI channel model. Furthermore, now with an equivalent matrix representation of the LOS part of the channel on the BS-to-RIS link in place, we can readily add the NLOS part and get the expression for ${\mathbf H}$ as given in (\ref{eq_H}). 

For the expression of ${\mathbf H}_c$ presented in Section II, we need to remind ourselves about the approach employed already in the ULA RIS case, e.g., in \cite{Rui_Zhang_RIS}, where, although the RIS parameters are between ${\mathbf h}$ and ${\mathbf H}$ in the actual reception model, the signal part is ${\mathbf h}^T{\mathrm {diag}}({\mathbf w}^{*}){\mathbf H}{\mathbf f}x$, where ${\mathrm{diag}}({\mathbf v})$ denotes the diagonal matrix resulting from listing the vector ${\mathbf v}$ elements in its main diagonal in the same order. However, ${\mathbf h}^T{\mathrm {diag}}({\mathbf w}^{*}) = {\mathbf w}^{H}{\mathrm{diag}({\mathbf h})}$, thus the signal part is equal to ${\mathbf w}^H{\mathrm {diag}}({\mathbf h}){\mathbf H}{\mathbf f}x$. However, ${\mathrm {diag}}({\mathbf h}){\mathbf H} = {\mathbf h}\odot {\mathbf H}$, thus the composite channel becomes ${\mathbf H}_c = {\mathbf h} \odot {\mathbf H}$, i.e., the column Hadamard product of ${\mathbf h}$ with ${\mathbf H}$.

\section{Proof of $G_e\leq 1$ for MRT and SMRO}\label{app_Ge}
For SMRO, we see that the theoretical maximum $G_e$ from Property 1 is given as $G_{e,max}^{(SMRO)} = (1/{MN^2})(c_{L,1}^2c_{L,2}^2MN^2 + c_{L,1}^2c_{N,2}^2MN + c_{N,1}^2N) = 
c_{L,1}^2c_{L,2}^2 + \frac{c_{L,1}^2c_{N,2}^2}{N}+\frac{c_{N,1}^2}{MN}
\leq   c_{L,1}^2c_{L,2}^2 + c_{L,1}^2c_{N,2}^2 + c_{N,1}^2$, since $M,N\geq1$. By substituting $c_{N,2}^2=1-c_{L,2}^2$, after performing cancellation of terms, and noticing that $c_{L,1}^2 + c_{N,1}^2=1$, we get that $G_{e,max}^{(SMRO)} \leq 1$, with equality iff $c_{L,1}=c_{L,2}=1$, or when there is no NLOS part on both links. 

For MRT, we get in a similar fashion that $G_{e,max}^{(MRT)} = (1/{MN^2})(c_{L,1}^2c_{L,2}^2MN^2 + (1- c_{L,1}^2c_{L,2}^2)MN) \leq c_{L,1}^2c_{L,2}^2 + (1/N)(1-c_{L,1}^2c_{L,2}^2)$, which is smaller than $1$, since $N\geq1$ and $0\leq c_{L,i} \leq 1$ for $i=1,~2$. We also observe that $1$ is achieved iff $c_{L,1}=c_{L,2} =1$, i.e., when only LOS parts exist on both links, similarly to the SMRO case.
\section{Proof of Property 1}\label{app_P1}
By using expectation and matrix trace properties, e.g., ${\mathrm {tr}}({\mathbf A}{\mathbf B}) = {\mathrm {tr}}({\mathbf B}{\mathbf A})$, we can write 
$G_p^{(SMRO)}({\mathbf w},{\mathbf f})%
 = {\mathbf f}^H \mathbb{E}\{ {\mathbf H}_c^H {\mathbf w}{\mathbf w}^H{\mathbf H}_c \}{\mathbf f}$. \label{eq_DPO_ap}
First, we present a closed-form expression for the expectation $\mathbb{E}\{ {\mathbf H}_c^H {\mathbf w}{\mathbf w}^H{\mathbf H}_c \}$. We start by expressing ${\mathbf H}_c^H{\mathbf w}{\mathbf w}^H{\mathbf H}_c = \sum_{i=1}^N \sum_{j=1}^N ({\mathbf H}_c[i,.])^H w[i]
{\mathbf H}_c[j,.]w^*[j]$. We arrived at this by using the fact that for a matrix ${\mathbf A}$ and vector ${\mathbf x}$, with $L$ being the common number of columns in ${\mathbf A}$ and the number of elements in ${\mathbf x}$, we can write by using multiplication in blocks, ${\mathbf A}{\mathbf x} = \sum_{l=1}^{L}{\mathbf A}[\cdot,l]x[l]$, with $x[l]$ being the $lth$ ($1\leq l \leq L$) element of ${\mathbf x}$, then using this fact, together with the Hermitian expression, i.e. ${\mathbf x}^H{\mathbf A}^H=\sum_{l=1}^{L}x^*[l]({\mathbf A}[\cdot,l])^H$.%
\label{eq_DPO} 
Now, by using the expectation operator inside the double sum and recalling that ${\mathbf H}_c = {\mathbf h} \odot {\mathbf H}$, we get 
\begin{equation}
\begin{split}
\mathbb{E}\{{\mathbf H}_c^H{\mathbf w}{\mathbf w}^H{\mathbf H}_c \} %
&=\sum_{i=1}^N \sum_{j=1}^N w[i] w^*[j] \mathbb{E}\{ (h[i]{\mathbf H}[i,.])^H 
h[j]\\
&\times{\mathbf H}[j,.]\} =\sum_{i=1}^N \sum_{j=1}^N w[i] w^*[j] \mathbb{E}\{ h^*[i]h[j]\}\\
&\times \mathbb{E}\{({\mathbf H}[i,.])^H 
{\mathbf H}[j,.] \}, \label{eq_miles_1}
\end{split}
\end{equation}
where the last equation is due to the independence of ${\mathbf h} ~\text{and}~{\mathbf H}$. For the ${\mathbf h}$-related expectation term, we easily see that 
\begin{equation}
\begin{split}
\mathbb{E}\{ { h}[i]^*{ h}[j]\} &= \mathbb{E}\{ (c_{L,2}{ a}_{RU} [i] + c_{N,2}h_{N,2}[i])^H\\
&\times(c_{L,2}{ a}_{RU} [j] + c_{N,2}{ h}_{N,2}[j])\} \\
&=c_{L,2}^2 { a}_{RU} [i]^* { a}_{RU} [j] + c_{N,2}^2 \delta_{ij}, \label{eq_miles_2}
\end{split}
\end{equation}
where we used the fact that the mean of ${\mathbf h}_{N,2}$ is zero, and the independence of the elements of ${\mathbf h}_{N,2}$. In (\ref{eq_miles_2}), $\delta_{ij}$ is the discrete delta function taking the value $0$ for all values of $i~\text{and}~j$, except if $i=j$ in which case its value is 1. For the ${\mathbf H}$-related expectation term, we need a little more work, as follows. 
\begin{equation}
\begin{split}
\mathbb{E}\{({\mathbf H}[i,.])^H {\mathbf H}[j,.] \} &= \mathbb{E}\{ (c_{L,1}{a}_{BR}[i]{\mathbf  a}_B^T 
+ c_{N,1}{\mathbf H}_{N,2}[i,.])^H \\
&\times(c_{L,1}{ a}_{BR}{[i]}{\mathbf a}_B^T + c_{N,1}{\mathbf H}_{N,2}[j,.])\} =\\
&c_{L,1}^2a_{BR}[i]^*a_{BR}[j]{\mathbf a}_B^* {\mathbf a}_B^T + c_{N,1}^2 {\mathbf I}_{M}\delta_{ij}, \label{eq_miles_3}
\end{split}
\end{equation}
where, similarly to the ${\mathbf h}$ term, cross-terms of the product give zero means, and also the items in ${\mathbf H}_{N,2}$ are independent r.v.s with mean zero and unit variance. It remains to multiply the remaining ${\mathbf h}$ terms by the ${\mathbf H}$ ones, to get %

\begin{equation}
\begin{split}
\mathbb{E}\{ ({\mathbf H}_c[i,.])^H {\mathbf H}_c[j,.] \} &= c_{L,1}^2c_{L,2}^2 {\mathbf a}_{RU}[i]^*{\mathbf a}_{RU}[j]\\
&\times {\mathbf a}_{BR}[i]^*{\mathbf a}_{BR}[j]\, {\mathbf a}_B^* {\mathbf a}_B^T\\
&+ c_{N,1}^2c_{N,2}^2  {\mathbf I}_{M}\delta_{ij} \\
&+ c_{L,1}^2c_{N,2}^2 {\mathbf a}_{BR}[i]^*{\mathbf a}_{BR}[j] {\mathbf a}_B^*{\mathbf a}_B^T\delta_{ij}\\
&+c_{L,2}^2c_{N,1}^2a_{RU}[i]^*a_{RU}[j]{\mathbf I}_M\delta_{ij}. \label{eq_miles_4}
\end{split}
\end{equation}
Substituting (\ref{eq_miles_4}) in (\ref{eq_miles_1}) and performing the double summation for each of the four summands, we get the following expression 
\begin{equation}
\begin{split}
\mathbb{E}\{{\mathbf H}_c^H{\mathbf w}{\mathbf w}^H{\mathbf H}_c \}
&= c_{L,1}^2c_{L,2}^2  |{\mathbf w}^H ({\mathbf a}_{BR}\odot {\mathbf a}_{RU})|^2{\mathbf a}_B^* {\mathbf a}_B^T\\
&+c_{N,1}^2c_{N,2}^2  {\mathbf I}_{M}N+ c_{L,1}^2c_{N,2}^2  {\mathbf a}_B^*{\mathbf a}_B^TN\\
&+c_{L,2}^2c_{N,1}^2{\mathbf I}_MN. \label{eq_miles_5}
\end{split}
\end{equation}

Notably, from (\ref{eq_miles_5}), because of the existence of $\delta_{ij}$ in three of the four summands, after the overall summation in (\ref{eq_miles_1}) over $i~\text{and}~j$, the ${\mathbf w}$ term vanishes, releasing the factor $N$ shown in (\ref{eq_miles_5}). Now, noticing that $||{\mathbf f}||=1,~\text{and}~ c_{L,2}^2 + c_{N,2}^2=1$, we get the final expression for $G_{p}^{(SMRO)}({\mathbf w},{\mathbf f})$ as follows
\begin{equation}
\begin{split}
  G_{p}^{(SMRO)}({\mathbf w},{\mathbf f}) &= c_{L,1}^2c_{L,2}^2  |{\mathbf w}^H ({\mathbf a}_{BR}\odot {\mathbf a}_{RU})|^2 |{\mathbf f}^H{\mathbf a}_B^*|^2 \\
&+c_{L,1}^2c_{N,2}^2N|{\mathbf f}^H{\mathbf a}_B^*|^2 +  c_{N,1}^2N. \label{eq_last}
\end{split}
\end{equation}
For the rest of the property,
we readily see from (\ref{eq_last}) that $G_{p,max}^{(SMRO)} = c_{L,1}^2c_{L,2}^2MN^2 +
c_{L,1}^2c_{N,2}^2MN + c_{N,1}^2N$, achievable from the Cauchy-Schwartz inequality \cite{kreyszig1989introductory} if and only if ${\mathbf w}_{opt} = {\mathbf a}_{BR}\odot {\mathbf a}_{RU}$ in ${\cal UC}^N({\mathbb C})$ and ${\mathbf f}_{opt} = {\mathbf a}_B^*/||{\mathbf a}_B||= {\mathbf a}_B^*/\sqrt{M}$ in ${\cal S}^M({\mathbb C})$. This gives asymptotically the same performance as MRT for large values of $N$. 

\section{Proof of Property 2}\label{app_P2}
We present the generalization of the results in \cite{LIS_SGD} from a ULA RIS to a UPA one, based on the model presented in the text. By taking the trace of the terms in (\ref{eq_miles_5}), we reach the equation for the general power gain for a UPA RIS configuration. Indeed, after taking the trace in (\ref{eq_miles_5}), we get
\begin{equation}
\begin{split}
G_p^{(MRT)}({\mathbf w}) &= {\mathbb{E}}\{{\mathbf w}^H{\mathbf H}_c {\mathbf H}_c^H{\mathbf w}\}\\
&=\mathrm{tr}\{\mathbb{E}\{{\mathbf H}_c^H{\mathbf w}{\mathbf w}^H{\mathbf H}_c \}\} \\
&=c_{L,1}^2c_{L,2}^2 M |{\mathbf w}^H ({\mathbf a}_{BR}\odot {\mathbf a}_{RU})|^2\\ 
& + (1-c_{L,1}^2c_{L,2}^2)MN, \label{eq_almost_ap}
\end{split}
\end{equation}
which gives a maximum of $c_{L,1}^2c_{L,2}^2 MN^2 + (1-c_{L,1}^2c_{L,2}^2)MN$ if and only if ${\mathbf w} = {\mathbf a}_{BR}\odot {\mathbf a}_{RU}$ by the Schwartz inequality, concurring with \cite{LIS_SGD}. We note that, in deriving (\ref{eq_almost}), we have made use of the fact that ${\mathrm{tr}}({\mathbf A}{\mathbf B})= {\mathrm{tr}}({\mathbf B}{\mathbf A})$ as well as that expectation is a linear operator.

\section{Proof of Property 3}\label{app_P3}
From the previous two proofs,
we readily see from (\ref{eq_last}) that $G_{p,max}^{(SMRO)} = c_{L,1}^2c_{L,2}^2MN^2 +
c_{L,1}^2c_{N,2}^2MN + c_{N,1}^2N$, achievable for ${\mathbf w}_{opt} = {\mathbf a}_{BR}\odot {\mathbf a}_{RU}$ in ${\cal UC}^N({\mathbb C})$, and ${\mathbf f}_{opt} = {\mathbf a}_B^*/||{\mathbf a}_B||= {\mathbf a}_B^*/\sqrt{M}$ in ${\cal S}^M({\mathbb C})$. This gives asymptotically the same performance as MRT for large values of $N$, because $G_{e,max}^{(SMRO)}=(1/MN^2)(c_{L,1}^2c_{L,2}^2MN^2 +
c_{L,1}^2c_{N,2}^2MN + c_{N,1}^2N) \approx c_{L,1}^2c_{L,2}^2$ for $N\gg1$, which is the same with $G_{e,max}^{(MRT)}$ for $N\gg 1$.

\section{Proof of Corollary 1}\label{app_C1}
Subtracting the closed-form expression for $G_{p,max}^{(SMRO)}$ (Property 1) from that for $G_{p,max}^{(MRT)}$ (Property 2), and using $c_{N,2}^2=1-c_{L,2}^2$ and $c_{L,1}^2+c_{N,1}^2=1$, all terms proportional to $c_{L,1}^2c_{L,2}^2MN^2$ cancel, leaving $G_{p,max}^{(MRT)}-G_{p,max}^{(SMRO)}= MN - c_{L,1}^2 MN - c_{N,1}^2 N = c_{N,1}^2 MN - c_{N,1}^2 N = c_{N,1}^2N(M-1)$, as stated. Dividing by $MN^2$ gives the relative efficiency-gap expression.

\section{Proof of Property 4}\label{app_P4}
We consider algorithms that update RIS calibration phases and beamformer vectors (if applicable), on a frame-to-frame basis, as explained in the main text. Denote the local maximum average gain by $G_{p,max}({\mathbf a}_{RU}({\mathbf s}))$ generically, for both MRT and SMRO. Also, denote by ${\tilde G}_{p}({\mathbf a}_{RU}({\mathbf s}))$ the average gain using any other arbitrary algorithm of assigning the same parameters. We have explicitly introduced the random vector ${\mathbf a}_{RU}({\mathbf s})$ in the notation to stress the fact that average gains are local values that represent conditional expectation with conditioning on the frame-to-frame i.i.d. varying spatial channel parameter random vector ${\mathbf s}$. The ARV of the RIS-to-UE link, i.e., ${\mathbf a}_{RU}({\mathbf s})$ is a derived random vector of the random vector ${\mathbf s}$. Note that the global average gain of an arbitrary algorithm of assigning ${\mathbf w}$ and ${\mathbf f}$ is denoted by $G_{p,g}$, generically for both MRT and SMRO. Then, based on the iterative expectation rule \cite{yates}, $G_{p,g}$ is given as
\begin{equation}
\begin{split}
G_{p,g} &= {\mathbb E}_{\mathbf s}\{{\tilde G}_p({\mathbf a}_{RU}({\mathbf s}))\}
\leq {\mathbb E}_{\mathbf s}\{G_{p,max}({\mathbf a}_{RU}
({\mathbf s}))\}
= G_{p,max},
\end{split}
\end{equation}
where we used the notation ${\mathbb E}_{\mathbf s}$ to denote expectation with respect to ${\mathbf s}$, using the pdf of ${\mathbf s}$, $f_{\mathbf s}({\mathbf s})$, with support ${\cal S}_{\mathbf s}$.
The inequality comes from the fact that ${\tilde G}_p({\mathbf a}_{RU}({\mathbf s}))\leq G_{p,max}({\mathbf a}_{RU}({\mathbf s}))$ for all possible ${\mathbf s}$,\footnote{In general, the support for ${\mathbf s}$, ${\cal S}_{\mathbf s} =\{0\leq \theta_s \leq \pi\} \cap \{0\leq \phi_s \leq 2\pi\}$.} after taking expectations. Finally, the right equality follows from the fact that, for both SMRO and MRT, the maximum local values are independent of ${\mathbf s}$, as shown in (\ref{eq_Gpmax_SMRO}) and (\ref{eq_Gpmax_MRT}), respectively. Thus, Property 4 follows from the above equation.

\section{Derivation of the Euclidean Gradient of $f_{obj}^{(\chi,l)}({\mathbf w})$ for SMRO and MRT}\label{app_grad}
The objective function $f_{obj}^{(\chi,l)}({\mathbf w})$ has two summands, therefore we can write $\nabla f_{obj}^{(\chi,l)}{({\mathbf w})}= \nabla\hat{u}(Th-G_{e,inst}^{(\chi,l)}({\mathbf w}))-\lambda \nabla G_{e,inst}^{(\chi,l)}({\mathbf w})$, due to the linearity of the gradient. The first gradient is the gradient of a composite real function of two real functions, ${\hat u}(\cdot)$ and $G_{e,inst}^{(\chi,l)}({\mathbf w})$. Its Euclidean gradient is $-{\hat u}^{'}(Th-G_{e,inst}^{(\chi,l)}){\nabla \hat{G}}_{e,inst}^{(\chi,l)}({\mathbf w})$ where ${\hat u}^{'}(t)$ denotes the derivative of ${\hat u}(t) = \frac{1}{1+e^{-t}}$. Therefore, by using ${\hat u}^{'}(t) = \frac{\exp(-t)}{(1+\exp(-t))^2}$, the Euclidean gradient equals $-\frac{e^{-(Th-{\hat G}_{e,inst}^{(\chi,l)}({\mathbf w}))}}{({1+{e^{-(Th-{\hat G}_{e,inst}^{(\chi,l)}({\mathbf w}))}}})^2} {\nabla \hat{G}}_{e,inst}^{(\chi,l)}({\mathbf w}).$ For the second term, we get directly that its gradient is $-{\nabla G_{e,inst}}^{(\chi,l)}({\mathbf w}) $. Adding the two terms, we get that $\nabla f_{obj}^{(\chi,l)}{({\mathbf w})}= -\left( \frac{e^{-(Th-{\hat G}_{e,inst}^{(\chi,l)}({\mathbf w}))}}{({1+{e^{-(Th-{\hat G}_{e,inst}^{(\chi,l)}({\mathbf w}))}}})^2} +\lambda\right) \nabla G_{e,inst}^{(\chi,l)}({\mathbf w})$. Substituting the corresponding $\nabla G_{e,inst}^{(\chi,l)}({\mathbf w})$ expression for $\chi = \mathrm{{``}SMRO^{"}}~\text{or} ~ \mathrm{``RMRT"}$, we get the final expressions presented in Section III.

\section{Simplification of the update step in RSGD}\label{app_simp}
For the Riemannian gradient ${\mathbf v}_q$ of its Euclidean counterpart $g_q({\mathbf w}_q)$, a vector of size $N\times 1$, at iteration $q$ ($1\leq q \leq Q$), we need to find the projection of $${\mathbf g}_{q}({\mathbf w}_q) = \frac{1}{b} \sum_{l~\text{in}~{\cal I}_{q,b}}\nabla f_{obj}^{(\chi,l)}({\mathbf w}_q)$$ on the tangent space of ${\cal UC}^N({\mathbb C})$ at ${\mathbf w}_q$ \cite{Boumal}. Since the projection operator is linear, the projection of $g_q({\mathbf w}_q)$ on the tangent space at ${\mathbf w}_q$ is the sum of the $b$  individual projections of $\nabla f_{obj}^{(\chi,l)}({\mathbf w}_q)$, with ${l~\text{in}~{\cal I}_{q,b}}$, weighted by $1/b$. Let us employ the standard inner product  on ${\mathbb C}$, $\langle { x} ,  { y}  \rangle \doteq \operatorname{Re}({ x}^*{ y})$, for complex scalars $x~\text{and}~y$, the so-called complex inner product over the real field \cite{Gallier}. Without loss in generality, we drop $q$ from our consideration in order to simplify the notation. To find the Riemannian gradient of a function $f_{obj}^{(\chi,l)}({\mathbf w})$ with $1\leq l \leq K_{ch}$, one only needs to project its Euclidean gradient $\nabla f_{obj}({\mathbf w})$, determined in Appendix~\ref{app_grad}, on the tangent space at ${\mathbf w}$ \cite{Boumal}. It is straightforward to perform this for the $N$-product complex unit circle manifold ${\cal UC}^N({\mathbb C})$, since ${\mathbf w}$ is the normal direction at ${\mathbf w}$. Since the elements of ${\mathbf w}$ have unit magnitude, upon using the standard inner product above, we can find the tangent part of any vector on the product manifold ${\mathbb C}^N$ by subtracting from the original vector its normal component element by element \cite{Boumal}. For $\nabla f_{obj}^{(\chi,l)}({\mathbf w})$, this process results in a tangent vector, ${\mathbf v} = \nabla f_{obj}^{(\chi,l)}({\mathbf w}) - \operatorname{Re}\{\nabla f_{obj}^{(\chi,l)}({\mathbf w}) \odot {\mathbf w}^* \}\odot {\mathbf w}$. By noticing that ${\mathbf w}^*\odot{\mathbf w} = ones(N,1)$, where $ones(N,1)$ is a size $N\times 1$ vector with unit elements, one easily gets that ${\mathbf v} = \nabla f_{obj}^{(\chi,l)}({\mathbf w})\odot{\mathbf w}^*\odot{\mathbf w} -  \operatorname{Re}\{\nabla f_{obj}^{(\chi,l)}({\mathbf w}) \odot {\mathbf w}^* \}\odot {\mathbf w} = \left(\nabla f_{obj}^{(\chi,l)}({\mathbf w})\odot{\mathbf w}^*-  \operatorname{Re}\{\nabla f_{obj}^{(\chi,l)}({\mathbf w})\odot{\mathbf w}^*\}\right)\odot {\mathbf w}= j \operatorname{Im}\{\nabla f_{obj}^{(\chi,l)}({\mathbf w})\odot{\mathbf w}^*\}\odot{\mathbf w}$. This form of ${\mathbf v}$ gives a simplified representation of the RSGD method that uses the manifold exponential map as expressed in Algorithm 1. Note that since each element in ${\mathbf w}$ has magnitude 1, this representation has an interesting interpretation as a complex vector with element $i$ ($1\leq i \leq N$) of magnitude equal to $|(\operatorname{Im}\{\nabla f_{obj}^{(\chi,l)}({\mathbf w})\odot{\mathbf w}^*\})[i]|$ and angle equal to $\operatorname{Arg}(\{\nabla f_{obj}^{(\chi,l)}({\mathbf w})\odot{\mathbf w}^*\}[i]) + \operatorname{Arg}({\mathbf w}) + 90^{\circ}$ and thus equal to the original angle of the element $w[i]$ plus $\pm 90^{\circ}$, where the $+$ sign applies if $(\operatorname{Im}\{\nabla f_{obj}^{(\chi,l)}({\mathbf w})\odot{\mathbf w}^*\})[i]\ge 0$, otherwise the $-$ sign applies.

\bibliographystyle{IEEEtran}
\bibliography{ref_7}

\end{document}